\RequirePackage{fix-cm} %
\PassOptionsToPackage{table,dvipsnames}{xcolor}
\documentclass[%
 reprint,
superscriptaddress,
nofootinbib,
 amsmath,amssymb,
 aps,
pra,
]{revtex4-2}

\usepackage{macros}
\usepackage{booktabs}
\usepackage{bibunits}
\usepackage{subfiles}
\usepackage{graphicx}
\usepackage{caption}
\usepackage{rotating}
\usepackage[export]{adjustbox} %
\newcommand{\stoptocentries}{\global\let\savedaddcontentsline\addcontentsline\gdef\addcontentsline##1##2##3{}}
\newcommand{\starttocentries}{\let\addcontentsline\savedaddcontentsline}

\definecolor{terracotta}{HTML}{E2725B} %

\begin{document}

\title{Magic gates below the color code threshold}

\author{Sivaprasad Omanakuttan}
\email[]{sivaprasad.thattupurackalomanakuttan@jpmchase.com}
\author{Anthony Alexiades Armenakas}
\author{Joseph Sullivan}
\author{Yuwei Jin}
\author{Zichang He}
\author{Tianyi Hao}
\author{Pragna Subrahmanya}
\affiliation{Global Technology Applied Research, JPMorganChase, New York, NY 10017, USA}
\author{Diego Forlivesi}
\affiliation{Quantinuum, Terrington House, Cambridge, CB2 1NL, UK}
\author{Natalie C. Brown}
\affiliation{Quantinuum, Broomfield, CO 80021, USA}
\author{Karl Mayer}
\affiliation{Quantinuum, Broomfield, CO 80021, USA}
\author{Chris N. Self}
\affiliation{Quantinuum, Terrington House, Cambridge, CB2 1NL, UK}
\author{Ciarán Ryan-Anderson}
\author{Tzvetan S. Metodi}
\author{David Hayes}
\affiliation{Quantinuum, Broomfield, CO 80021, USA}
\author{David Amaro}
\affiliation{Quantinuum, Partnership House, Carlisle Place, London SW1P 1BX, UK}
\author{Michael A. Perlin}
\email[]{michael.perlin@jpmchase.com}
\author{Ruslan Shaydulin}
\affiliation{Global Technology Applied Research, JPMorganChase, New York, NY 10017, USA}

\makeatletter
\let\@date\@empty
\makeatother

\begin{bibunit}[apsrev4-2]
\begin{abstract}
Large-scale quantum computation requires suppressing logical error rates, which can be done by increasing the distance of an error correcting code as long as physical error rates are below a certain threshold.
Universal quantum computation further requires suppressing logical errors across a universal gate set, which includes non-Clifford (magic) gates with real-time feedback.
We study the performance of the distance-3 and the distance-5 color codes on the 4.8.8 and 6.6.6 lattices for both Steane-style memory cycles and $T$ gates on the Quantinuum Helios device.
For memory, we observe a logical error rate per error correction cycle of $\approx1.6\times 10^{-4}$ for both distance-5 codes, with an error suppression factor of $\Lambda_{3/5}^{\text{mem}}\approx 2$ over the distance-3 color code.
For $T$ gates, we observe an entanglement infidelity of $3.5^{+0.5}_{-0.5}\times 10^{-4}$ for the 4.8.8 code and $4.1^{+0.6}_{-0.5}\times 10^{-4}$ for the 6.6.6 code at distance 5, with respective error suppression factors of $\Lambda_{3/5}^{T}=1.8^{+0.4}_{-0.3}$ and $\Lambda_{3/5}^{T}=1.6^{+0.3}_{-0.2}$.
We execute sequences of up to 1000 $T$ gates, demonstrating coherent logical information processing and the stable operation of a quantum computer for up to six minutes and 200,000 physical two-qubit gates.
Our $T$-gate data implies the ability to synthesize arbitrary logical single-qubit rotations to an expected error of $\approx 4\times10^{-3}$, which includes both gate and synthesis error.
Together with recent Clifford-gate experiments~\cite{lavasani_color_2026}, our results show that larger color codes can suppress errors across a universal gate set.
\end{abstract}

\maketitle
\stoptocentries

\section{Introduction}
\label{sec:introduction}
Practical quantum algorithms require logical error rates many orders of magnitude below those of physical operations~\cite{gidney_how_2025, dalzell_quantum_2025, babbush_grand_2025, 2510.07273, 2504.01897}.
Quantum error correction provides a path to reaching these error rates.
When physical error rates are below a threshold~\cite{kitaev_quantum_1997}, 
logical error rates are suppressed exponentially with the distance $d$ of an error-correcting code~\cite{fowler_surface_2012}.
The ratio $\Lambda$ of the logical error rates at distances $d$ and $d+2$, measures this gain.
Experiments have observed $\Lambda>1$ for logical memories in surface and color codes~\cite{acharya_suppressing_2023, acharya_quantum_2025, bluvstein_architectural_2025, lacroix_scaling_2025, lavasani_color_2026} and for transversal two-qubit Clifford gates in color codes~\cite{lavasani_color_2026}.
Clifford gates alone, however, are not universal.
Universal quantum computation also requires a non-Clifford magic gate, such as the $T$ gate, whose error must fall with code distance as well.

The Eastin--Knill theorem establishes that no quantum error-correcting code admits a universal set of transversal logical gates~\cite{eastin_knill_2009}, so in any given code a universal gate set requires at least one logical gate to be implemented in a non-transversal manner.
The two-dimensional color code, for example, has transversal Clifford operations but no transversal non-Clifford gates.
A logical $T$ gate can instead be applied by consuming the freshly prepared magic state $\ket{T}_L=T_L\ket{+}_L$~\cite{gottesman_chuang_1999, zhou_leung_chuang_2000, bravyi_universal_2005}. 
Past experiments have prepared encoded magic states~\cite{ye_logical_2023, gupta_encoding_2024, daguerre_experimental_2025, rodriguez_experimental_2025, rosenfeld_cultivation_2025} and applied logical non-Clifford gates~\cite{postler_demonstration_2022, bluvstein_logical_2024, pogorelov_experimental_2024, dasu_breaking_2025, bluvstein_architectural_2025, perlin_fault-tolerant_2026}.
These gates, however, were applied in codes of distance at most three, so they cannot show whether the error of a non-Clifford gate decreases as the code distance grows.

\begin{figure*}[t]
  \centering
  \includegraphics[width=\textwidth]{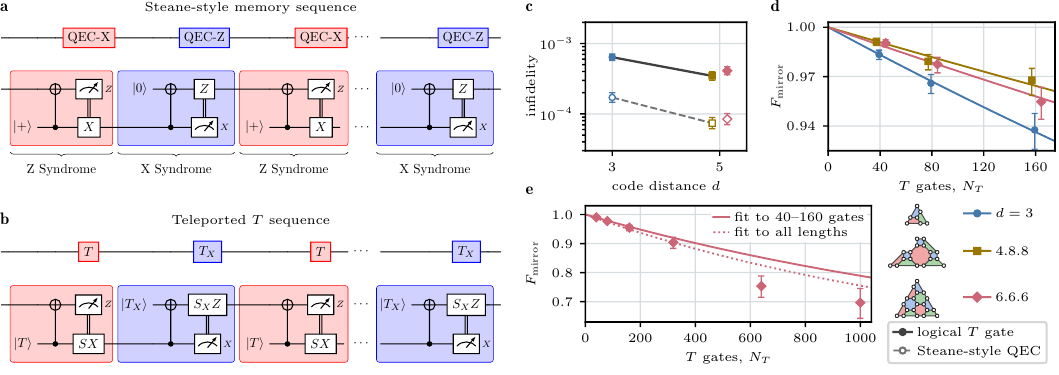}
  \caption{\textbf{Teleportation-based error correction and logical $T$ gates.}
\textbf{a}, Circuit for Steane-style quantum error correction (QEC).
A logical qubit is teleported repeatedly onto fresh $\ket{+}_L$ and $\ket{0}_L$ states, which measure $Z$ syndromes (red, QEC-X) and $X$ syndromes (blue, QEC-Z).
\textbf{b}, Circuit for a teleportation-based sequence of repeated $T$ gates, with rotations alternating about the $Z$ axis ($T$, red) and the $X$ axis ($T_X=HTH$, blue).
Each gate consumes a magic state, $\ket{T}=T\ket{+}$ or $\ket{T_X}=H\ket{T}$, followed by a conditional $SX$ or $S_XZ$ correction, where $S_X=HSH$.
The second half of the $T$ sequence mirrors the first half, to return a logical qubit to its initial state.
\textbf{c}, Infidelity per teleportation versus code distance $d$.
Filled markers show the entanglement infidelity per $T$ gate, $\epsilon_T$, obtained from a fit to to data with 40, 80, and 160 $T$ gates.
Open markers show the probability of a logical error per teleportation step in Steane-style QEC, pooled over 40 and 80 teleportations.
\textbf{d}, Mirror fidelity $F_{\mathrm{mirror}}$, the fraction of shots that return to their input state, versus the number of $T$ gates $N_T$, for 40, 80, and 160 gates in three color codes.
Each line is a fit to $F_{\mathrm{mirror}}=\frac{1}{2}+A(1-\frac{4}{3}\epsilon_T)^{N_T}$ (see Methods).
\textbf{e}, Mirror fidelity $F_{\mathrm{mirror}}$ of the 6.6.6 code in sequences from 40 to 1000 $T$ gates, which probe the limits of current hardware.
The solid line is the fit of \textbf{d} to 40, 80, and 160 gates, and the dotted line is the same fit to all six sequence lengths.
The two resulting values of $\epsilon_T$ agree within the statistical uncertainty, though the fidelity of the longest $T$ sequences also suggests the possibility of non-exponential decay with sequence length.
Error bars are one-sigma Wilson confidence intervals.
Markers in \textbf{c} and \textbf{d} are offset horizontally for clarity.}
\label{fig:overview}
\end{figure*}

In this work, we demonstrate magic gates below the threshold in color codes.
Using a 98-qubit trapped-ion quantum computer~\cite{ransford_helios_2026}, we implement teleportation-based protocols for consuming resource states in distance-3 and distance-5 color codes (Fig.~\ref{fig:overview}).
Our experiments use both the square-octagon (4.8.8) and the hexagonal (6.6.6) color code at distance 5~\cite{bombin_color_2006, landahl_fault-tolerant_2011}.
We first execute repeated cycles of Steane-style quantum error correction~\cite{steane_active_1997, knill_fault-tolerant_2004, knill_quantum_2005} (Fig.~\ref{fig:overview}a), which teleports quantum data onto new qubits prepared in Clifford resource states, thereby implementing single-shot quantum memory.
Our memory experiments apply 40 and 80 teleportations, that is, 20 and 40 full cycles of quantum error correction, and the probability of a logical error per teleportation halves from distance 3 to 5 ($\Lambda_{3/5}^{\text{mem}}\approx2$).
We then execute the same experiments with magic resource states to implement repeated $T$ gates with real-time decoding~\cite{perlin_bootstrap_2026} (Fig.~\ref{fig:overview}b).
Relative to the distance-3 color code, the 4.8.8 and 6.6.6 codes at distance 5 lower the error per $T$ gate by factors of $\Lambda_{3/5}^{T}=1.8^{+0.4}_{-0.3}$ and $\Lambda_{3/5}^{T}=1.6^{+0.3}_{-0.2}$.
To probe the limits of current hardware, we also run sequences of up to 1000 logical $T$ gates in the 6.6.6 color code.
The longest of these sequences run for about six minutes and use about 200,000 physical two-qubit gates while achieving a logical fidelity of $0.70^{+0.05}_{-0.05}$, and an overall infidelity per $T$ gate that is consistent with that of our shortest sequences to within 1.6 standard deviations.

\section{Results}
\label{sec:magic_gates_below_threshold}

We perform logical-memory and SU(2) mirror experiments in the distance-3 and 
distance-5 color codes on the 4.8.8 and 6.6.6 lattices.
Both experiments repeatedly consume freshly prepared resource states with teleportation-style gadgets, shown in Fig.~\ref{fig:overview}a,b.
These circuits differ only in the resource state ($\ket{+},\ket{0}$ versus $\ket{T},\ket{T_X}$) consumed and the conditional correction (Pauli versus Clifford).
In the SU(2) mirror experiments, the consumption of magic states implements logical $T$ and $T^\dagger$ gates about alternating $Z$ and $X$ axes, with conditional Clifford corrections.
A random sequence of these gates is followed by its inverse, so that an ideal circuit returns the logical qubit to its input state.
In both experiments, the destructive measurements provide $X$- and $Z$-basis syndrome data in an alternating fashion, and the teleportation-style consumption has the added benefit of mitigating leakage error.

The memory experiments provide a best-case performance baseline for the SU(2) mirror experiments, because the memory experiments have the same general circuit structure with a simpler implementation.
Pauli resource states have shorter preparation circuits and a higher probability of successful state preparation than magic states.
The preparation of Pauli resource states therefore introduces fewer opportunities for faults and requires fewer repeated attempts, reducing idling time for the data block.
Moreover, the memory experiment requires no real-time processing of measurement data, since its Pauli corrections can be deferred and accounted for virtually, in software.
Memory experiments can therefore be decoded using the complete syndrome record of a circuit, because no operation in the circuit depends on earlier measurement results.
In contrast, the conditional Clifford correction of every $T$ gate must be chosen during execution, and can only use syndromes from the past measurement record.

\subsection{Steane-style memory experiment}
\label{sec:memory}

\begin{figure*}[t]
\centering
\includegraphics[width=\textwidth]{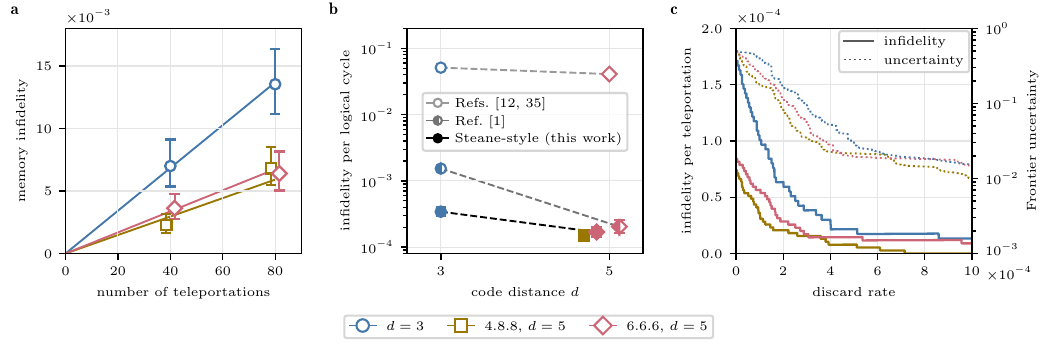}
\caption{\textbf{Steane-style quantum error correction.}
\textbf{a}, Memory infidelity, or the fraction of shots in which a logical qubit does not return to its initial state, as function of the number of teleportations in a memory circuit.
All shots are decoded with Frontier~\cite{leverrier_frontier_2026}, using the full syndrome history of the shot.
The fit lines are pinned to zero.
\textbf{b},
Infidelity per logical cycle versus code distance, for this work (filled markers), for earlier color-code memories with superdense syndrome extraction~\cite{gidney_new_2023}, Ref.~\cite{lavasani_color_2026} (half-filled markers), and Refs.~\cite{lacroix_scaling_2025, sivak_reinforcement_2025} (open markers).
A logical cycle here corresponds to one fault-tolerant cycle of quantum error correction: two teleportations in our memory experiment ($X$ and $Z$), or $d$ rounds of syndrome extraction in the other experiments.
Markers at $d=5$ are offset horizontally for clarity.
The error bars of Refs.~\cite{lacroix_scaling_2025, sivak_reinforcement_2025} are the reported uncertainties of the two separate experiments, and all other error bars in \textbf{a} and \textbf{b} are one-sigma Wilson confidence intervals.
\textbf{c}, Infidelity per teleportation of the retained shots (solid lines, left axis) when discarding the shots with the highest Frontier uncertainty (Methods), and the largest Frontier uncertainty among the retained shots (dotted lines, right axis).
Here discard rate is the number of discarded shots divided by the total number of teleportations in a shot.
}
\label{fig:memory}
\end{figure*}

Our Steane-style memory experiment is summarized in Fig.~\ref{fig:overview}.
At each step, a logical qubit teleports into a freshly prepared stabilizer state, and the transversal measurement of the previous data block yields a complete syndrome of one type ($X$ or $Z$). 
Because corrections are Pauli and can be tracked in software, decoding does not need to occur during the experiment.
Indeed, unlike the $T$ sequence experiment, measurement data from memory experiment can be post-processed offline to compare the performance of different decoders.
We benchmark several decoders this way (Supplementary Section~\ref{sec:si_memory_decoding}, Supplementary Table~\ref{tab:si_memory_decoder_failures} and Supplementary Fig.~\ref{fig:si_memory_decoder_suppression}).
Altogether, unless specified otherwise we report memory results using the Frontier decoder~\cite{leverrier_frontier_2026}, which is given the complete syndrome record of every circuit.
 
In Steane-style QEC, syndrome information is a byproduct of teleportation. 
Teleportation with $\ket{+}_L$ corrects $X$ errors and teleportation using $\ket{0}_L$ corrects $Z$ errors, so alternating the two resource states corrects both (Fig.~\ref{fig:overview}a).
Earlier experiments demonstrated repeated Steane correction in the distance-3 code~\cite{postler_steane_2024} and logical teleportation~\cite{paetznick_logical_2024, ryan-anderson_high-fidelity_2024, bluvstein_architectural_2025,perlin_fault-tolerant_2026}.

The overhead of Steane-style error correction lies in preparing the resource states, which must be flagged so that an accepted state can correct up to $(d-1)/2$ faults, and this overhead grows with the code distance. 
We compare the \qcode{7,1,3} distance-3 code, the smallest color code, with \qcode{17,1,5} and \qcode{19,1,5}, which are the distance-5 color codes on the 4.8.8 and 6.6.6 lattices.
All three codes are self-dual, so $\ket{0}_L$ gives $\ket{+}_L$ by a transversal $H$ gate.
To reduce the state preparation overhead, we optimized the $\ket{0}_L$ circuits (Methods).
For the 4.8.8 code, the integer-linear-programming construction of Ref.~\cite{criger_ilp_state_preparation_2026} requires 53 CNOT gates, and the same method gives 76 CNOT gates for the 6.6.6 code, compared with 71 and 120 for earlier fault-tolerant constructions~\cite{peham_state_preparation_2025}.
A distance-5 resource state still requires about five to seven times as many CNOT gates as a distance-3 code resource state, and two to three times the CNOT depth (Supplementary Fig.~\ref{fig:si_prep_counts}).
We use a repeat-until-success (RUS) approach for preparing the resource states, wherein a state succeeds only if all flags have the expected measurement outcome.
The acceptance rates of our $\ket{0}_L$ states of the 4.8.8 and 6.6.6 codes are 93\% and 89\%, respectively, whereas it is 99\% for the distance-3 code.
If an attempt is rejected, we repeat the state preparation up to the RUS limit of the experiment.

In each shot of the memory experiment, we initialize one of the $\ket{0}_L$, $\ket{1}_L$, $\ket{+}_L$, or $\ket{-}_L$ states, chosen at random.
When perform 40 or 80 teleportations using a fresh $\ket{0}_L$ or $\ket{+}_L$ resource state, and measure the final qubits in the same basis as the initial state.
For this experiment, we set an RUS limit of three attempts for each resource state preparation.
99.9\%, 98.3\%, and 93.9\% of the shots in the distance-3, 4.8.8, and 6.6.6 codes are completed within the RUS limit, and the rest of the shots are discarded (RUS shot discard rates in future experiments can be suppressed by increasing the RUS limit, which we find does not affect logical error rates Supplementary Fig.~\ref{fig:si_memory_rus_limit}).
A completed shot fails if its decoded final state differs from the prepared initial state.
The memory infidelity is then the fraction of these shots that fail, and the infidelity per teleportation is the number of failures divided by the total number of teleportations.

Fig.~\ref{fig:memory} shows the main results of our memory experiments.
The infidelity per teleportation reduces approximately by a factor of 2 from distance 3 to distance 5, i.e., from $1.7\times10^{-4}$ in the distance-3 code to $7.4\times10^{-5}$ and $8.4\times10^{-5}$ in the 4.8.8 and 6.6.6 codes (Supplementary Table~\ref{tab:datasets}).
This gives us suppression factors of $\Lambda_{3/5}^{\text{mem}}=2.32^{+0.63}_{-0.50}$ and $2.03^{+0.55}_{-0.43}$ (one-sigma intervals unless stated otherwise). 
The memory infidelity grows in proportion to the number of teleportations (Fig.~\ref{fig:memory}a).
The improvement in memory comes mainly from $Z$-eigenstate inputs.
For $X$-eigenstate inputs, the suppression factors are $1.58^{+0.51}_{-0.39}$ and $1.43^{+0.46}_{-0.35}$, within two sigma of no suppression (Supplementary Fig.~\ref{fig:si_memory_basis}).
We note that memory cycles on random or entangled logical data would get corrupted at an average over the $X$ and $Z$ logical error rates.

The distance-5 gain persists for every decoder we tested (Methods). 
Tesseract~\cite{beni_tesseract_2025}, which also uses the complete syndrome record of each shot after execution, gives values comparable to those of Frontier (Supplementary Section~\ref{sec:si_memory_decoding}).
A lookup table decoder that uses only the syndrome data provided by the destructive measurement of an individual block achieves $\Lambda_{3/5}^{\text{mem}}=1.86$ and 1.51, meaning that a gain from $d=3$ to 5 does not require correlated syndrome information between blocks.
We note that the Bootstrap decoder~\cite{perlin_bootstrap_2026} we use in our later $T$ sequences reduces to this uncorrelated single-block decoding when there are no feedforward $S$ gates, as in the memory circuit.

In addition to a decoding result, Frontier returns an uncertainty metric that can be used as an offline criterion for discarding shots with a high likelihood of decoding errors.
Discarding the shots with the highest Frontier uncertainty can significantly lower the infidelity per teleportation (Fig.~\ref{fig:memory}c; Methods).
At a discard rate of $2\times10^{-4}$ per teleportation, which removes 0.8\% and 1.6\% of the shots at 40 and 80 teleportations, the error suppression factors become $\Lambda_{3/5}^{\text{mem}}=3.1^{+1.7}_{-1.1}$ and $2.2^{+1.1}_{-0.7}$ (Supplementary Section~\ref{sec:si_postselection}).
Because the fraction of discarded shots grows with the length of a computation, we use this postselection only to characterize the remaining errors; our main results keep every completed shot without additional postselection on the Frontier uncertainty.

Previous color-code memory experiments~\cite{lacroix_scaling_2025, lavasani_color_2026} are natural points of comparison for our Steane-style memory results.
We highlight the color-code experiment of Ref.~\cite{lavasani_color_2026}, which was carried out on the same hardware.
The quantity of interest is the logical error rate per full cycle of fault-tolerant quantum error correction, which is $d$ rounds of superdense syndrome extraction in Ref.~\cite{lavasani_color_2026}, and a two teleportations (one for each of $X$ and $Z$) in our experiment.
Two teleportations in the distance-3 code have a joint logical error rate of $3.4^{+0.6}_{-0.5}\times10^{-4}$, less than a quarter of the $1.5\times10^{-3}$ logical error rate of three superdense syndrome extraction rounds in Ref.~\cite{lavasani_color_2026}.
In that experiment, however, six distance-3 and two distance-5 memory experiments ran in parallel in each shot~\cite{lavasani_color_2026}, which may contribute to this difference.
At distance 5, the two approaches give similar infidelities per logical cycle.
Because our distance-3 infidelity is materially lower while the distance-5 infidelities are similar, our suppression factors of about two are smaller than the factor of about 7.5 per logical cycle with superdense syndrome extraction on the same hardware (see Fig.~\ref{fig:memory}b; the suppression factor of $\Lambda=11$ reported in Ref~\cite{lavasani_color_2026} is computed per round of syndrome extraction, rather than per logical cycle).

\begin{figure*}[t]
\centering
\includegraphics[width=\textwidth]{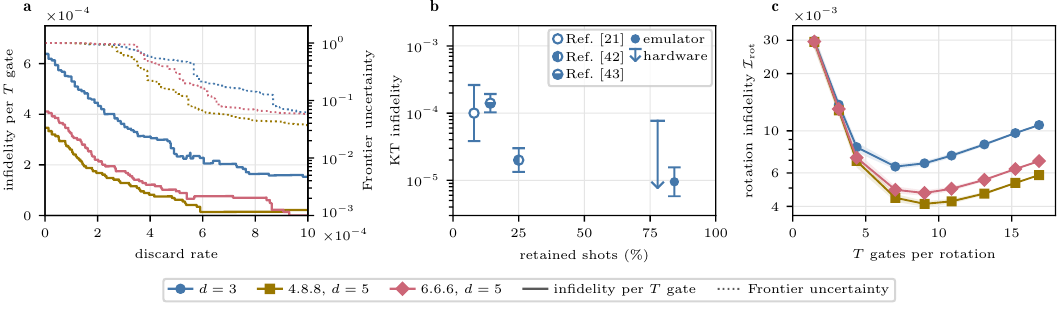}
  \caption{\textbf{Postselection, magic-state characterization, and synthesized rotations.}
\textbf{a}, Infidelity per $T$ gate (solid lines, left axis) of the retained shots and the largest Frontier uncertainty (dotted lines, right axis), versus the discard rate per $T$ gate.
 The discard rate is the number of discarded shots divided by the total number of $T$ gates, with the 40-, 80-, and 160-gate shots combined (Supplementary Section~\ref{sec:si_postselection}).
\textbf{b}, Infidelity of the distance-3 code magic state, measured by kickback tomography (KT), versus the fraction of successful (retained) state preparation attempts.
On Quantinuum Helios, none of the 38,929 shots kept out of 50,000 showed an error, so the bar and arrow mark a one-sided 95\% confidence interval.
The solid marker shows the same circuit simulated with a Quantinuum Helios noise model, and the other markers show distance-3 magic states prepared by cultivation in Refs.~\cite{rosenfeld_cultivation_2025}, \cite{liao_magic_2026}, and \cite{garner_early_2026} (Supplementary Section~\ref{sec:si_kickback}).
Error bars are one-sigma Wilson intervals.
\textbf{c}, Expected entanglement infidelity of a Haar-random SU(2) gate as a function of the number of $T$ gates in a unitary gate decomposition, when accounting for both synthesis and gate errors.
Longer sequences approximate a rotation more accurately, but use more noisy $T$ gates.
Infidelities are averaged over 40 samples of a Haar-random SU(2) gate, compiled using Ref.~\cite{hao_trasyn_2025}.
Shaded bands indicate standard error.
}
\label{fig:rotation}
\end{figure*}

\subsection{Benchmarking logical $T$ gates}
\label{sec:benchmarking_logical_T_gates}

Our $T$ gate experiments are summarized in Fig.~\ref{fig:overview}.
We implement a logical $T$ gate in the color code by consuming a magic state $\ket{T}_L$ using a teleportation-style gadget shown in Fig.~\ref{fig:overview}b.
A sequence of $T$ gates is a non-Clifford circuit, so conditional corrections must be applied actively and cannot be tracked in software.
Determining corrections requires real-time decoding, which we describe in more detail in Sec.~\ref{sec:timing}. 

To characterize a single logical $T$ gate we introduce a procedure that we call SU(2) mirror benchmarking.
In this procedure, a sequence of alternating $T_Z=T$ and $T_X=HTH$ gates is performed such that their combined logical operation is the identity gate.
The two kinds of teleportation implementing the $T_Z$ and $T_X$ gates correct $X$ and $Z$ errors as a byproduct.
This approach avoids the costly sampling overhead of direct state tomography~\cite{rosenfeld_cultivation_2025} and the additional QEC cycles needed for benchmarking via a Ramsey sequence~\cite{perlin_fault-tolerant_2026}.

Specifically, for each shot we prepare a random initial state chosen from $\{\ket{0}_L, \ket{1}_L, \ket{+}_L, \ket{-}_L\}$, apply a forward sequence of alternating $T_Z$ and $T_X$ gates or their inverses, apply the inverse of the forward sequence, and finally measure the qubit in the basis of the initial state (Methods).
The choice of an initial state and the $T$ gates to invert in the forward sequence is made randomly on a shot-by-shot basis.
Each mirror circuit therefore consists of an even number of teleportations, $N_T$, each with a freshly prepared magic state.
A shot ``passes'' if its final logical measurement agrees with its initial state, and the mirror fidelity $F_{\mathrm{mirror}}$ is the fraction of shots that pass.
We obtain the entanglement infidelity per $T$ gate, $\epsilon_T$, by fitting $F_{\mathrm{mirror}}=\frac{1}{2}+A(1-\frac{4}{3}\epsilon_T)^{N_T}$, the decay expected under logical depolarizing noise, with a free parameter $A\leq\frac{1}{2}$ that accounts for state preparation and measurement errors that are independent of the sequence length (Methods).

We applied SU(2) mirror sequences of $N_T=40$, 80, and 160 gates in all three codes (Supplementary Section~\ref{sec:si_t_sequence}).
Fitting the three lengths gives $\epsilon_T=6.39^{+0.68}_{-0.63}\times10^{-4}$ in the distance-3 code, $3.46^{+0.51}_{-0.46}\times10^{-4}$ in the 4.8.8 code, and $4.11^{+0.55}_{-0.51}\times10^{-4}$ in the 6.6.6 code (Fig.~\ref{fig:overview}c,d).
The distance-5 codes thus suppress the infidelity per $T$ gate by factors of $\Lambda_{3/5}^{T}=1.84^{+0.35}_{-0.29}$ and $1.55^{+0.28}_{-0.23}$.
Our logical infidelity per $T$ gate in the distance-3 code is about four times lower than the infidelity of $2.7(4)\times10^{-3}$ measured with a Ramsey sequence in Ref.~\cite{perlin_fault-tolerant_2026}, and the lowest previously reported in this code~\cite{postler_demonstration_2022, pogorelov_experimental_2024, mayer_benchmarking_2024, garner_early_2026}.

To test the robustness of the infidelity per gate at longer sequence lengths, and to probe the limits of current hardware, we also applied sequences of 320, 640, and 1000 gates in the 6.6.6 code, with an RUS limit of six attempts per resource state.
A shot with 1000 $T$ gates runs for about six minutes and uses on average 200,000 physical two-qubit gates (Supplementary Table~\ref{tab:si_resources}).
The mirror fidelity is 90.4\% after 320 gates, 75.4\% after 640 gates, and 69.6\% after 1000 gates (Fig.~\ref{fig:overview}e).
The corresponding infidelities per $T$ gate lie 0.8, 2.4, and 1.6 standard deviations above the fit to the 40- to 160-gate sequences (Supplementary Section~\ref{sec:si_t_sequence}).
We therefore see no substantial increase of the error per gate over about six minutes of operation.
Fitting all six lengths gives $\epsilon_T=5.04^{+0.46}_{-0.43}\times10^{-4}$, which agrees with the fit to 40, 80, and 160 gates to within statistical uncertainty at one standard deviation (Fig.~\ref{fig:overview}e and Supplementary Section~\ref{sec:si_t_sequence}).

Shots in which a magic state preparation routine exceeds its RUS budget are aborted, and are excluded from our reported infidelities.
Pooled over the 40-, 80-, and 160-gate sequences, this occurred in 0.2\%, 3.2\%, and 2.1\% of the shots in the distance-3, 4.8.8, and 6.6.6 codes, and the fraction grows with the sequence length, to 0.6\%, 6.8\%, and 7.2\% at 160 gates (Supplementary Table~\ref{tab:si_hardware_mirrors}).
RUS shot discard rates in future experiments can be suppressed by increasing the RUS limit, which we find does not affect logical error rates (Supplementary Fig.~\ref{fig:si_rus_limit}).

We use a variant of the Bootstrap decoder~\cite{perlin_bootstrap_2026} to make real-time decoding decisions in our $T$ sequences using only the syndromes measured up to that point (Methods).
As in the memory experiment, offline postselection lowers infidelities in the retained $T$-sequence data (Fig.~\ref{fig:rotation}a; Methods).
After all hardware data is collected, we use Frontier~\cite{leverrier_frontier_2026} to evaluate the real-time decisions made by Bootstrap.
To this end, we use the full syndrome record for each shot and a circuit-level noise model to estimate the posterior probability of at least one incorrect real-time decoding decision.

Fig.~\ref{fig:rotation}a shows the infidelities achievable by discarding the shots with the greatest Frontier uncertainty.
At a discard rate of $2\times10^{-4}$ per $T$ gate, which removes 0.8--3.0\% of the 40-, 80-, and 160-gate shots, $\epsilon_T$ falls to $4.46\times10^{-4}$ in the distance-3 code, $1.68\times10^{-4}$ in the 4.8.8 code, and $2.20\times10^{-4}$ in the 6.6.6 code.
The suppression factors then rise to $\Lambda_{3/5}^{T}=2.66^{+0.72}_{-0.55}$ and $2.02^{+0.49}_{-0.39}$, compared with 1.84 and 1.55 without postselection.
The discard rate is thus commensurate with the logical error rate: it is below $\epsilon_T$ without postselection in every code, and it lowers $\epsilon_T$ by $1.8$--$1.9\times10^{-4}$.
Circuits of the same depth can therefore still be run with few shots discarded, and the kept shots have a lower error rate.

The tradeoff between the quality of the input magic states and the effort to produce them is central to the performance of the logical $T$ gates in this experiment.
Our circuits to prepare these states use flag gadgets to identify states with uncorrectable errors.
Stricter flagging lowers the logical error rate of the accepted magic state but also lowers the acceptance rate.
Because qubit resources are finite, a lower acceptance rate results in a deeper circuit, and in turn longer idling times for data qubits.
For the distance-3 code, we use the flag-based preparation of Ref.~\cite{perlin_fault-tolerant_2026}.
For the distance-5 codes, we use a multi-agent search based on large language models~\cite{virk_swarmresearch_2026} to maximize the acceptance rate subject to an upper bound on the logical error rate (Methods and Supplementary Section~\ref{sec:si_ai_optimization}).
In both distance-5 preparations, no single fault leads to an accepted logical error, but some pairs of faults do (Methods).
These pairs, however, dominate only at lower physical error rates.
For the error parameters of Helios, the simulated preparation error grows close to cubically with the physical error rate, as expected at distance 5 (Supplementary Fig.~\ref{fig:si_t_prep_scaling}).

\subsection{Kickback tomography in the distance-3 code}

As part of our state preparation efforts, we characterize the distance-3 magic state with kickback tomography (KT)~\cite{rosenfeld_cultivation_2025}.
We apply KT to $\ket{H}_L$, the $+1$ eigenstate of a logical Hadamard operator, which is Clifford-equivalent to $\ket{T}_L$.
The logical infidelity of $\ket{H}_L$ in the KT protocol maps onto the probability of a $-1$ outcome in the measurement of a logical $H$ operator, conditioned on passing multiple rounds of error detection (Supplementary Section~\ref{sec:si_kickback}).
We run 50,000 shots of KT tomography, of which 38,929 ($\sim 78\%$) pass error detection.
No passing shots return $-1$, which bounds the logical error rate of the $\ket{H}_L$ state from above by $p_{\mathrm{KT}}<7.7\times10^{-5}$ using the rule of three (a one-sided 95\% confidence interval).
Fig.~\ref{fig:rotation}b compares this bound with the distance-3 magic states prepared by cultivation in Refs.~\cite{rosenfeld_cultivation_2025, liao_magic_2026, garner_early_2026}.
Our $T$-gate sequences with the distance-3 color code prepare logical $\ket{T}_L$ states with the same flagged circuit as that in our KT experiments, but without the error detection rounds of KT (Supplementary Section~\ref{sec:si_t_prep_hardware}).

\subsection{Arbitrary single-qubit rotations}
\label{sec:rotations}

Our $T$ sequence experiments can be used to infer the fidelity of Haar-random logical single-qubit gates compiled in color codes on Quantinuum Helios.
The Hadamard and $T$ gates generate a group that is dense in SU(2)~\cite{kitaev_quantum_1997, boykin_new_2000}.
A general single-qubit SU(2) gate $U$ can therefore be approximated by sequence of $T$ gates about alternating $Z$ and $X$ axes, together with a pair of single-qubit Clifford gates $C_{\mathrm{I}}$ and $C_{\mathrm{F}}$,
\begin{equation}
U \approx C_{\mathrm{F}} \cdots  T_Z^{\sigma_4}\, T_X^{\sigma_3}\, T_Z^{\sigma_2}\, T_X^{\sigma_1} C_{\mathrm{I}},
\label{eq:su2}
\end{equation}
where the signs $\sigma_j=\pm1$ toggle the placement of feedforward $S$ and $S_X$ gates in the $T$ sequence of Fig.~\ref{fig:overview}b, and the approximation error falls exponentially with the length of the sequence~\cite{ross_selinger_2016}.
The first half of each $T$ sequence executed in this work has the form of Eq.~\ref{eq:su2}, without $C_{\mathrm{I}}$ and $C_{\mathrm{F}}$, while the second half is the inverse of the first.
Each such experiment thereby implements a random SU(2) gate (modulo Cliffords) and its inverse, which is the origin of the name for SU(2) mirror benchmarking.

Approximating an SU(2) gate using the sequence in Eq.~\ref{eq:su2} involves a tradeoff: a longer sequence generally improves the accuracy of the decomposition, but accumulates more $T$-gate errors.
The overall infidelity of the target SU(2) gate is therefore minimized at an intermediate number of $T$ gates~\cite{omanakuttan_threshold_2025} (Fig.~\ref{fig:rotation}c; Supplementary Section~\ref{sec:si_rotation_synthesis}).
We numerically synthesized $T$ sequences for Haar-random SU(2) gates~\cite{hao_trasyn_2025} using our experimentally obtained infidelities $\epsilon_T$ under the depolarizing-noise model in Fig.~\ref{fig:rotation}c.
For the distance-3 color code, we thereby find a mean achievable SU(2) gate entanglement infidelity of $6.5\times10^{-3}$ with 7 $T$ gates.
For the 4.8.8 and 6.6.6 codes, the achievable entanglement infidelity is $4.1\times10^{-3}$ and $4.7\times10^{-3}$, respectively, with 9 $T$ gates.
The achievable SU(2) gate infidelity thus falls by factors of about 1.6 and 1.4 at our measured error rates for the logical $T$ gate.
These factors are smaller than the $T$-gate suppression factor $\Lambda_{3/5}^{T}$ because the optimal sequence length is longer for the distance-5 codes.

\begin{figure*}[!t]
\centering
\includegraphics[width=\textwidth]{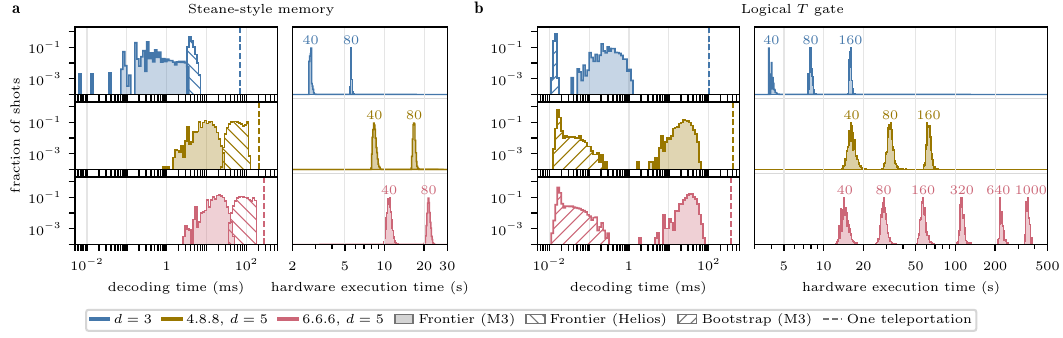}
\caption{\textbf{Decoding and hardware execution times.}
\textbf{a}, Timing histograms for Steane-style memory experiments with 40 and 80 teleportations: 
Decoding time per teleportation (left) and hardware execution time for one shot (right).
Decoding was performed offline using a streaming implementation of Frontier~\cite{leverrier_frontier_2026} on the Quantinuum Helios control system (hatched) and on a laptop with an Apple M3 Max processor (filled).
\textbf{b}, Timing histograms for SU(2) mirror benchmarking experiments.
Decoding time per $T$ gate (left) and hardware execution time for one shot (right).
The Bootstrap decoder (hatched) chose the corrections during the experiments, and its calls were rerun on the recorded syndromes on an Apple M3 Max processor, which used Frontier (filled) to decode the same syndromes.
Dashed lines indicate the median execution time of one teleportation or $T$ gate.
Shots with no detected error, which Frontier decodes in less than $10^{-3}$\,ms on the laptop, are not shown: 26.4\%, 1.5\%, and 0.7\% of the memory shots and 26.5\%, 0.6\%, and 0.2\% of the mirror shots in the distance-3, 4.8.8, and 6.6.6 codes. 
Each distribution is normalized to the remaining shots.}
\label{fig:timing}
\end{figure*}

\subsection{Real-time decoding}
\label{sec:timing}

Since our memory experiments are Clifford, they do not require real-time decoding.
We therefore decode them offline.
To this end, we decode each shot by passing its entire syndrome history to the Frontier decoder~\cite{leverrier_frontier_2026}, both on the control system of Quantinuum Helios, and on an Apple M3 Max laptop.
The current Quantinuum Helios control system runs a streaming WebAssembly version of Frontier, which is 5 to 16 times slower than Frontier on a laptop.
Altogether, decoding with Frondier on the current control system takes a median of 3.9, 57, and 87\,ms per teleportation in the distance-3, 4.8.8, and 6.6.6 codes, well below the median execution time of a teleportation, 69, 210, and 271\,ms, so the control system decodes the memory syndromes faster than they are measured.

Our SU(2) mirror experiments require real-time decoding for every $T$ gate, which we perform using a variant of the Bootstrap decoder~\cite{perlin_bootstrap_2026}. 
Our experimental setup did not allow us to isolate the runtime of the Bootstrap decoder in each shot of the experiment.
To estimate the decoder runtime, we time it separately on a Apple M3 Max processor by ``replaying'' the experiment, passing the offline decoder the same syndrome history that it received online.
We measure a typical call to the Bootstrap decoder to take about 1--20\,\textmu s for all three codes considered in this work.
The slowest calls are the rare ones in which no set of at most $(d-1)/2$ faults in the decoding region can explain recently observed syndromes, causing the decoder to fall back to an expensive search for errors of higher fault weight.
The more expensive searches take up to 50\,\textmu s, 5.8\,ms, and 7.1\,ms in the distance-3, 4.8.8, and 6.6.6 codes (Supplementary Table~\ref{tab:si_timing}).
Even the slowest decisions are more than 50 times faster than the $T$ gate teleportation (Fig.~\ref{fig:timing}b).

Finally, we study the possibility of using the Frontier decoder as a fallback for the Bootstrap decoder in $T$-gate experiments.
In a small fraction of its calls, the Bootstrap decoder cannot identify a suitable correction that is consistent with its syndrome history.
In this case, as a fallback Bootstrap decodes using a naive code-capacity lookup table.
Frontier could replace this fallback.
We note that Frontier shows better logical error fidelities than Bootstrap in memory experiments (see Supplementary Fig.~\ref{fig:si_memory_decoder_suppression}), which suggests that using Frontier as a fallback for Bootstrap may improve the fidelity of the $T$ gate in future experiments.
On the Quantinuum Helios control system, Frontier decodes windows of the same size in less than a quarter of the median execution time of a $T$ gate (Fig.~\ref{fig:timing}), so its throughput would suffice for the $T$ sequences; whether each call returns within one teleportation remains to be tested.

\section{Discussion}
\label{sec:discussion}

In this work, we demonstrate that scaling the color code suppresses the logical error rate of the $T$ gate.
Concretely, we run circuits with up to 160 logical $T$ gates in the distance-3 color code and up to 1000 logical $T$ gates in the distance-5 color code on a 6.6.6 lattice, all with real-time decoding, and observe a suppression of the $T$-gate error rate with growing code distance.

The measured logical error rate of the $T$ gate is much higher than the error rates of the magic state preparation circuit or the transversal CNOT used to consume this state. 
This points to the idling of the data qubit during the magic state preparation as the likely bottleneck for improved fidelities.
Idling primarily arises from the limited number of available qubits in the current hardware.
In the current experiment, we create each magic state on demand, and a distance-5 $T$ gate takes about four times longer than a distance-3 $T$ gate (Supplementary Table~\ref{tab:si_timing}). Reducing this idling time, either by parallelizing the state preparation over multiple factories or by improving the state preparation circuits, is the major opportunity for improving the overall $T$ gate fidelity.

Our $T$ sequence experiments use a simple Bootstrap decoder.
Introducing more sophisticated fallback or hierarchical decoding strategies may therefore further improve the logical error rate of the $T$ gate.
Notably, we observe that Frontier improves the logical error rate as compared to Bootstrap decoder for our memory experiments (Supplementary Fig.~\ref{fig:si_memory_decoder_suppression}).
The error model matters as well. 
With a device-unaware error model that has the faults assumed by the Bootstrap decoder~\cite{perlin_bootstrap_2026} and sets every error probability to $10^{-3}$, 
Frontier finds 1.4 to 1.9 times as many memory failures as with a detailed circuit-level model (Supplementary Fig.~\ref{fig:si_memory_dem_comparison}). 
The timing data show that Frontier on the control system decodes faster than the syndromes are measured, making it a viable path for improving the logical error rate of $T$ gates.

Realizing large-scale universal fault-tolerant quantum computing with color codes would require growing the distance beyond the $d=5$ demonstrated in this work. 
Combined with Ref.~\cite{lavasani_color_2026}, our results show that trapped-ion hardware has advanced to a point where the error rate of a universal gate set can be suppressed by growing color code distance. 
If this trend persists at larger code distances, color codes would become a practical option for realizing quantum applications at scale.

\section*{Methods}
\label{sec:methods}

\subsection*{Resource-state preparation}
Every teleportation uses a freshly prepared resource state, so the error of each teleportation depends on the quality of these states.
Each resource state therefore includes flag measurements on ancilla qubits, and an attempt is accepted only if all flag measurements return the desired outcome.
After a failed attempt, the resource state is prepared again  while the data block idles.
We allow at most three attempts in the memory experiments.
In the mirror experiments, every stabilizer-state and magic-state preparation has at most three attempts in the distance-3 code and five at distance 5, or six in the 6.6.6 sequences of 320, 640, and 1000 gates.
A shot in which a preparation fails in every allowed attempt ends without a logical outcome.
Such shots are identified during execution of the experiments: 99.9\%, 98.3\%, and 93.9\% of the memory shots and 99.8\%, 96.8\%, and 97.9\% of the 40-, 80-, and 160-gate mirror shots complete in the distance-3, 4.8.8, and 6.6.6 codes (Supplementary Tables~\ref{tab:si_memory_decoder_failures} and~\ref{tab:si_hardware_mirrors}).
Lowering the limit does not change the fidelity of the complete shots beyond the statistical uncertainty (Supplementary Figs.~\ref{fig:si_memory_rus_limit} and~\ref{fig:si_rus_limit}).

We prepare the stabilizer resource states as $\ket{0}_L$ fault tolerantly and obtain $\ket{+}_L$ by transversal $H$, which is possible because all three codes are self-dual.
In the distance-3 code, we use the circuit of Ref.~\cite{goto_minimizing_2016}, in which a single flag ancilla measures the logical operator $Z_L$ and makes a non-fault-tolerant encoder fault tolerant.
For the distance-5 codes, we use the integer-linear-programming construction of Ref.~\cite{criger_ilp_state_preparation_2026}, which needs fewer CNOT gates than earlier constructions~\cite{peham_state_preparation_2025}.
The 4.8.8 circuit is the $\qcode{17,1,5}$ circuit of that reference, with 53 CNOT gates and 9 ancillas.
We constructed the 6.6.6 circuit, with 76 CNOT gates and 13 ancillas, by the same method (Supplementary Section~\ref{sec:si_clifford_states}).
The 160-gate mirror sequences used a revised 4.8.8 circuit in which one flag measurement is distributed across both ancilla qubits of a cat state (Supplementary Fig.~\ref{fig:si_prep_488_shorter}).

A magic state is not the eigenstate of a logical Pauli operator: $\ket{T}_L$ is the $+1$ eigenstate of $W_L=T_LX_LT_L^\dagger$~\cite{chamberland_very_2020}.
Our magic-state preparations therefore measure $W_L$ in place of $Z_L$, which requires non-Clifford gates.
In the distance-3 code, we use the flagged preparation of Ref.~\cite{perlin_fault-tolerant_2026}, which has five flag ancillas.
One detects faults in the encoder, two form a Bell pair that measures $W_L$, and two measure a $Z$-type and an $X$-type weight-4 stabilizer (Supplementary Sections~\ref{sec:si_kickback} and~\ref{sec:si_t_prep_hardware}).
For the distance-5 codes, we designed new preparations, described below.

Magic-state preparations, including zero-level distillation~\cite{itogawa_zld_2024} and magic-state cultivation~\cite{gidney_magic_2024}, discard every attempt in which an error is detected.
Stricter flagging lowers the error of an accepted state, but it rejects more attempts and lengthens each one, and every rejected attempt lengthens the time during which the data block idles.
For repeated $T$ gates, a preparation therefore needs a high acceptance probability and a short circuit as well as a low error of the accepted state.
In simulations, additional flags can even raise the error of the teleported gate while they lower the error of the accepted state (Supplementary Section~\ref{sec:si_t_state}).

We designed the distance-5 preparations for this trade-off with an automated search~\cite{virk_swarmresearch_2026}.
In this search, language-model agents (Claude Opus 5.5) modify the flag gadgets and the order of commuting gates to obtain better circuits.
The objective is to maximize the acceptance probability subject to an upper bound on the logical error of the accepted state after noiseless error correction.
During the search, each candidate is simulated with every $T$ gate replaced by $S$, so that stabilizer simulation suffices.
The retained candidates are then simulated with their $T$ gates restored (Supplementary Section~\ref{sec:si_ai_optimization}).

Both distance-5 preparations used on hardware come from this search, but they follow different strategies (Supplementary Section~\ref{sec:si_t_prep_hardware}).
The 4.8.8 circuit encodes $T_L\ket{+}_L$ on the full 17-qubit block with a Clifford+$T$ encoder, which is not fault tolerant on its own.
Stabilizer measurements are therefore interleaved with the encoding, and two Bell pairs measure $W_L$.
The circuit contains 140 CNOT gates and 35 $T$ and $T^\dagger$ gates, and it makes 23 flag measurements on 18 ancilla qubits, five of which are reset and reused.
In simulation with noise, it accepts 86\% of attempts with an error of $1.2\times10^{-6}$ after noiseless error correction, and a teleported $T$ gate using it has a lower error than one using zero-level distillation (Supplementary Section~\ref{sec:si_t_state}).

The 6.6.6 circuit instead flags errors while the magic state is still in a smaller code (Supplementary Section~\ref{sec:si_t_prep_hardware} and Supplementary Fig.~\ref{fig:si_666_t_prep}).
A physical $T$ state is first encoded into a seven-qubit distance-3 block.
On this block, one $X$-type stabilizer measurement detects $Z$-type errors from the encoder, and two Bell pairs are coupled to the block to measure $W_L$.
Twelve further qubits then grow the distance-3 block into the 19-qubit code.
Because this growth is unitary, every stabilizer of the 19-qubit code has a fixed expected outcome.
We measure these stabilizers and read out the two Bell pairs at the same time, which completes the $W_L$ measurement.
The circuit contains 143 CNOT gates and 15 $T$ and $T^\dagger$ gates on 37 qubits, and it makes 19 flag measurements.
In simulation with noise, it accepts 86\% of attempts with an error of $2.6\times10^{-7}$ after noiseless error correction, and a teleported $T$ gate using it also has a lower error than one using zero-level distillation.

Both distance-5 preparations tolerate any single fault, but not every pair of faults, so at low noise their errors scale quadratically with the physical error rate.
At error rates comparable to those of our device, these fault pairs account for 21\% of the simulated error of the accepted state in the 4.8.8 code and 5\% in the 6.6.6 code (Supplementary Section~\ref{sec:si_t_state}).

\subsection*{Logical memory and decoding}
Each memory shot prepares one of $\ket{0}_L$, $\ket{1}_L$, $\ket{+}_L$, and $\ket{-}_L$ and applies 40 or 80 teleportations through alternating $\ket{+}_L$ and $\ket{0}_L$ resource states (Fig.~\ref{fig:overview}a).
In each teleportation, the data block is coupled to a freshly prepared resource state by transversal gates and then measured transversally.
This readout gives a complete syndrome of one type and a logical outcome.
The outcome determines a Pauli correction, which is tracked in software rather than applied.
After the last teleportation, the block is measured in the input basis.

The memory shots are decoded after execution.
For each code, input basis, and number of teleportations, we generate a detector error model from a fixed circuit-level noise model by propagating each fault through the executed circuit (Supplementary Section~\ref{sec:si_memory_decoding}).
The models include only accepted preparation attempts, so the idling caused by rejected attempts is not modeled.
This model predicts detection-event fractions 1.3 to 1.9 times those measured, compared with 4.5 to 5.5 times for a device-unaware model (Supplementary Fig.~\ref{fig:si_memory_dem_comparison}d).
We compare three decoders on these models.
Frontier~\cite{leverrier_frontier_2026}, our primary decoder, approximates maximum-likelihood decoding: it sums the probabilities of the most likely fault sets compatible with the syndromes and returns the most probable logical outcome.
Tesseract~\cite{beni_tesseract_2025} approximates it differently, with a pruned search for the single most likely fault set.
Both decoders are run on the complete record of each shot and in a windowed mode that decodes eight blocks, keeps the corrections of the first two, and advances by two.
A lookup table that decodes each syndrome on its own serves as a baseline that uses no information from other teleportations.

Frontier also estimates the probability that a decoded outcome is wrong.
From the syndrome record and the noise model, it computes the probability of each logical outcome.
The Frontier uncertainty of a shot is the probability, under this noise model, that the outcome chosen by the decoder is wrong (Supplementary Section~\ref{sec:si_postselection}).
We rank the shots of each experiment by their Frontier uncertainty and discard those with the largest values.
Every experiment uses the same discard rate, defined as the number of discarded shots divided by the number of complete shots and by the number of teleportations (Fig.~\ref{fig:memory}c).
The ranking uses only the syndromes, never the final outcomes.
Because it requires the complete record, however, it characterizes the retained shots after the run rather than acting as a decision during a computation.
For the mirror shots, Frontier computes the uncertainty of the corrections that the Bootstrap decoder applied during execution (Fig.~\ref{fig:rotation}a; Supplementary Section~\ref{sec:si_postselection}).

\subsection*{SU(2) mirror benchmarking and real-time decoding}
Each mirror circuit starts from one of the logical states $\ket{0}_L$, $\ket{1}_L$, $\ket{+}_L$, and $\ket{-}_L$, applies a random sequence of $N_T/2$ teleported $T$ gates about alternating $Z$ and $X$ axes, and then applies its inverse.
Each gate in the forward sequence is $T$ or $T^\dagger$ with equal probability.
The inverse applies the same gates in reverse order, with $T$ and $T^\dagger$ exchanged.
A $T^\dagger$ gate uses the same magic state as a $T$ gate about the same axis, and its correction is set by the decoded outcome, the tracked Pauli frame, and the intended gate (Supplementary Section~\ref{sec:si_t_sequence}).
We used $N_T=40$, 80, and 160 in all three codes, and also 320, 640, and 1000 in the 6.6.6 code.

Unlike the memory, the mirror circuits must be decoded during execution.
After each teleportation, the decoded outcome determines whether a logical $S$ correction is needed (Fig.~\ref{fig:overview}b).
The correction only has to be applied before the block is read out in the next teleportation, so the decoder has one teleportation in which to return each decision using only the syndromes measured up to that point.
Unlike Pauli corrections, the conditional $S$ and $S_X$ corrections convert $X$ and $Z$ errors, respectively, into $Y$ errors, spreading a residual error from the previous injection across both syndrome types and making it harder to do active feedback.
To account for this, the Bootstrap decoder~\cite{perlin_bootstrap_2026} combines its own earlier decisions with the three (distance-3 code) or four (distance-5 codes) most recent syndromes.
It then searches for sets of at most $(d-1)/2$ faults in any four or five consecutive teleportations, respectively, that explain these syndromes.
If no such set exists, it repeats the search with one more fault and uses the result only if every solution implies the same correction.
Otherwise, it uses the decision of a single-block lookup table.
The fault patterns it searches and the lookup table are computed before execution, so its work per teleportation does not depend on the length of the sequence.

The decoder also needs earlier syndromes before its first correction.
Each shot therefore starts with one (distance-3 code) or two (distance-5 codes) teleportations through stabilizer states~\cite{perlin_bootstrap_2026}.
One more such teleportation precedes the inverse sequence, so that no two consecutive teleportations are in the same basis.
These teleportations are not counted in $N_T$, but their errors are included in $1-F_{\mathrm{mirror}}$.

We obtain the error per $T$ gate from how the mirror fidelity decays with the number of gates.
We model each teleported gate as the ideal gate followed by logical depolarizing noise with entanglement infidelity $\epsilon_T$, which shrinks the Bloch vector by a factor $1-\frac{4}{3}\epsilon_T$.
The mirror fidelity then decays as $F_{\mathrm{mirror}}=\frac{1}{2}+A(1-\frac{4}{3}\epsilon_T)^{N_T}$.
The amplitude $A\leq\frac{1}{2}$ accounts for errors in state preparation and readout, which do not grow with $N_T$.
We fit $\epsilon_T$ and $A$ to the measured fidelities by maximum likelihood.
In every code, the best fit gives $A=\frac{1}{2}$, so the data show no separate preparation and readout error (Supplementary Section~\ref{sec:si_t_sequence}).

The headline rates use the lengths measured in all three codes, 40, 80, and 160 gates.
For the 6.6.6 code, we also fit all six lengths, up to 1000 gates.
The suppression factor $\Lambda_{3/5}^{T}$ is the ratio of the fitted $\epsilon_T$ in the distance-3 code to that in a distance-5 code.
For the memory, the infidelity per teleportation is the number of failures divided by the number of teleportations in complete shots, combining 40 and 80 teleportations.
All rates and suppression factors carry one-sigma intervals (Supplementary Sections~\ref{sec:si_memory_decoding} and~\ref{sec:si_t_sequence}).

\section*{Data Availability}
The data that support the findings of this study are available at \href{https://github.com/Quantinuum/data-color-code-magic-below-threshold}{https://github.com/Quantinuum/data-color-code-magic-below-threshold}.

\section*{Acknowledgments}
We thank all the member of the quantum computing team in GTAR for the helpful discussions and support at different stages of this work.
We thank Joshua Savory, Joan Drailing, and Michael Mills
for the assistance with the implementation of the experimental protocols in the Quantinuum devices.
We thank Ali Lavasani for useful discussions about the superdense syndrome extraction in color code and DEM generation for decoding.
We thank Matt DeCross for the help in data management.
We thank Rob Otter for executive support of this work.

\section*{Author Contributions}
S.O., M.A.P., and R.S. conceived the project and set its initial direction and scope in discussions with all authors.
M.A.P. devised the SU(2) mirror benchmarking protocol for measuring the fidelity of logical $T$ gates.
M.A.P., Y.J., T.H., S.O., and A.A.A. developed the Guppy software infrastructure used for this work.
M.A.P. and Y.J. conceived and implemented real-time decoding on Helios in Guppy.
S.O. and J.S. studied zero-level distillation and magic-state cultivation for the distance-5 codes.
S.O., Z.H., P.S., and R.S. developed the multi-agent search for the distance-5 magic-state preparations, based on noise models provided by D.F. and D.A.
Z.H. and S.O. implemented and analyzed the Clifford-state preparations for the distance-5 codes.
S.O. and A.A.A. conceived the modified kickback tomography protocol and performed and analyzed its experiments.
S.O. and A.A.A. performed the Steane-style QEC and SU(2) mirror benchmarking experiments and analyzed the data.
S.O., M.A.P, and A.A.A. generated the detector error models used for decoding the experimental data.
A.A.A., S.O., and D.F. developed the Frontier uncertainty analysis and applied it to the data.
N.C.B., S.O., and Y.J. carried out the real-time decoding analysis of the experiments.
K.M., C.N.S., T.S.M., and D.H. provided guidance and advice for hardware and benchmarking protocols.
All authors contributed to the writing of the manuscript and to shaping the project.

\section*{Competing Interests}
The authors declare no competing interests.

\section*{Additional Information}
Supplementary Information is available for this paper.

\putbib[bib]

\end{bibunit}
\clearpage
\newpage
\starttocentries

\begin{bibunit}[apsrev4-2]

\setcounter{section}{0}
\setcounter{table}{0}
\setcounter{figure}{0}
\setcounter{equation}{0}
\makeatletter
\renewcommand{\thesection}{\arabic{section}}
\renewcommand{\thesubsection}{\thesection.\arabic{subsection}}
\renewcommand{\thesubsubsection}{\thesubsection.\arabic{subsubsection}}
\renewcommand{\p@subsection}{}
\renewcommand{\p@subsubsection}{}
\def\@seccntformat#1{\@ifundefined{#1@cntformat}{\csname the#1\endcsname.\quad}{\csname #1@cntformat\endcsname}}
\def\section@cntformat{\thesection.\quad}
\makeatother
\renewcommand{\thetable}{\arabic{table}}
\renewcommand{\thefigure}{\arabic{figure}}
\renewcommand{\theequation}{S\arabic{equation}}
\renewcommand{\tablename}{Supplementary Table}
\renewcommand{\figurename}{Supplementary Fig.}
\renewcommand{\theHsection}{S\arabic{section}}
\renewcommand{\theHtable}{S\arabic{table}}
\renewcommand{\theHfigure}{S\arabic{figure}}
\renewcommand{\theHequation}{S\arabic{equation}}

\onecolumngrid
\begin{center}
\textbf{\large Supplementary Information for\\[2pt]
``Magic gates below the color code threshold''}
\end{center}

\tableofcontents

\section{Codes and verified stabilizer resource states}
\label{sec:si_clifford_states}

\subsection{Codes and transversal gates}

\begin{figure*}[t]
    \centering
    \includegraphics[scale=1]{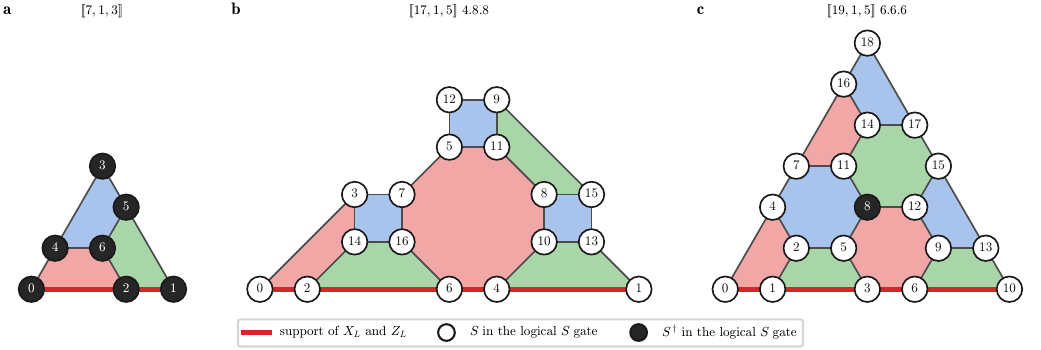}
    \caption{\textbf{Lattices of the three color codes.}
    \textbf{a}, $\qcode{7,1,3}$ distance-3 code.
    \textbf{b}, $\qcode{17,1,5}$ 4.8.8 code.
    \textbf{c}, $\qcode{19,1,5}$ 6.6.6 code.
    Qubits sit on the vertices and carry the labels used in all circuits.
    Each colored face supports one $X$-type and one $Z$-type stabilizer generator.
    The red line marks the set of qubits which supports the logical operators $X_L$ and $Z_L$.
    Filled circles mark the qubits that receive $S^\dagger$ in the transversal logical $S$ gate, and open circles mark those that receive $S$.}
    \label{fig:si_codes}
\end{figure*}

We use three self-dual CSS color codes~\cite{bombin_color_2006}: the $\qcode{7,1,3}$ code, the $\qcode{17,1,5}$ code on the square-octagon (4.8.8) lattice, and the $\qcode{19,1,5}$ code on the hexagonal (6.6.6) lattice, which we call the distance-3, 4.8.8, and 6.6.6 codes.
The qubits sit on the vertices of the lattice.
We denote each face by the set $f$ of qubits on its vertices.
Each face defines the stabilizer generators $X_f$ and $Z_f$, which apply $X$ and $Z$ to all qubits in $f$.
The logical operators $X_L$ and $Z_L$ apply $X$ and $Z$ to the set of $d$ qubits along one boundary.
Supplementary Fig.~\ref{fig:si_codes} shows the faces, the logical support, and the qubit labels used in all circuits.

The conditional correction of each teleported $T$ gate is a transversal logical $S$ or $S^\dagger$ gate (Supplementary Section~\ref{sec:si_t_sequence}).
The logical $S$ gate is $(S^\dagger)^{\otimes 7}$ in the distance-3 code and $S^{\otimes 17}$ in the 4.8.8 code.
In the 6.6.6 code, it applies $S^\dagger$ to qubit 8 and $S$ to all other qubits.
This is the only qubit on all three weight-6 faces.
Exchanging $S$ and $S^\dagger$ gives the logical $S^\dagger$ gate.

\subsection{Verified preparation of \texorpdfstring{$\ket{0}_L$}{|0>} and \texorpdfstring{$\ket{+}_L$}{|+>}}

We prepare each stabilizer resource state as $\ket{0}_L$ with a repeat-until-success protocol.
Because all three codes are self-dual, with $X$- and $Z$-type stabilizers on the same supports, transversal $H$ turns $\ket{0}_L$ into $\ket{+}_L$.
In each attempt, a non-fault-tolerant encoding circuit is combined with ancilla measurements that detect faults spreading to errors of weight greater than the number of faults.
An attempt is accepted if every ancilla returns 0.
Otherwise, the qubits are reset and the preparation is repeated.
The memory experiments allow at most three attempts per resource state.
A shot in which all three attempts fail ends are discarded.
In the mirror experiments, stabilizer states have the same attempt limit as the magic states.

The accepted state is fault tolerant if it  contains $s\le t=(d-1)/2$ faults.
For the distance-3 code, we use the eight-CNOT fault tolerant $\ket{0}_L$ of Ref.~\cite{goto_minimizing_2016}.
One ancilla then measures $Z_0Z_5Z_6$, a weight-3 representative of $Z_L$, with three more CNOT gates.

\begin{figure}[!htbp]
    \centering
    \includegraphics[scale=1]{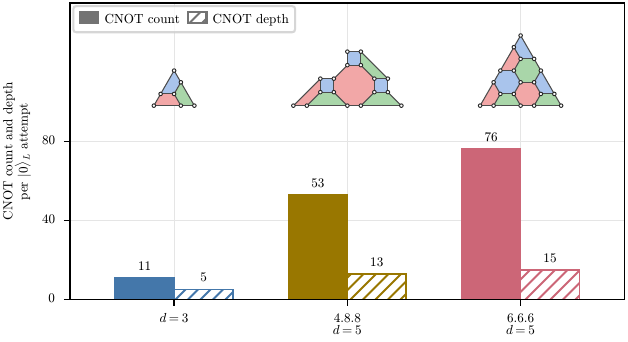}
    \caption{\textbf{Detials of the  $\ket{0}_L$ circuits.}
    CNOT count (filled bars) and CNOT depth (hatched bars) of one fault tolerant preparation circuit of the distance-3, 4.8.8, and 6.6.6 codes, 
    The drawings above the bars show the lattices of the three codes.
    The circuits use 1, 9, and 13 verification ancillas.
    The 4.8.8 values are for the circuit of Supplementary Fig.~\ref{fig:si_prep_488}.
    The shorter variant of Supplementary Fig.~\ref{fig:si_prep_488_shorter} has the same CNOT count but with a depth of 12.}
    \label{fig:si_prep_counts}
\end{figure}

\begin{figure}[!htbp]
    \centering
    \includegraphics{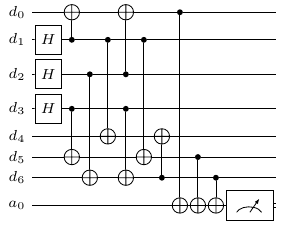}
    \caption{\textbf{$\ket{0}_L$ preparation for the $\qcode{7,1,3}$ distance-3 code.}
    Eight CNOT gates encode $\ket{0}_L$.
    The ancilla $a_0$ then measures $Z_0Z_5Z_6$, a weight-3 representative of $Z_L$. 
    Data qubits $d_0,\dots,d_6$ follow the labels of Supplementary Fig.~\ref{fig:si_codes}a.}
    \label{fig:si_prep_steane}
\end{figure}

\begin{figure}[!htbp]
    \centering
    \includegraphics[width=\textwidth]{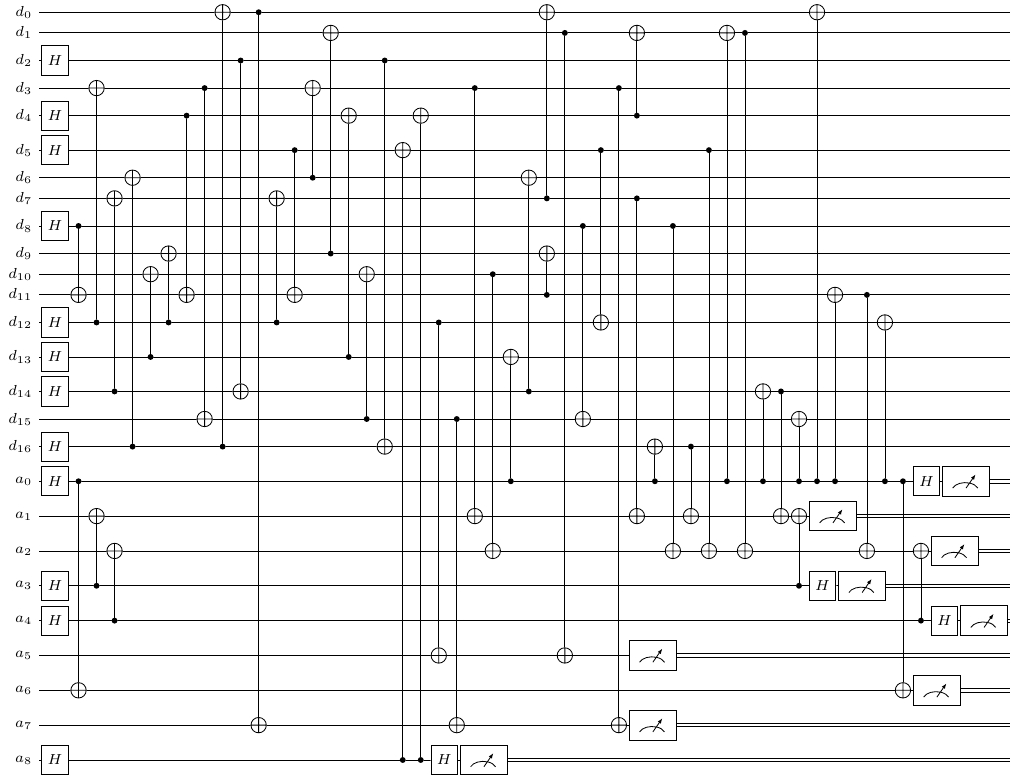}
    \caption{\textbf{$\ket{0}_L$ preparation for the $\qcode{17,1,5}$ 4.8.8 code.}
    The circuit of Ref.~\cite{criger_ilp_state_preparation_2026} interleaves the non-fault tolerant encoding of the logical $\ket{0}$ with checks on nine ancillas $a_0,\dots,a_8$ and uses 53 CNOT gates.
    Data qubits $d_0,\dots,d_{16}$ follow the labels of Supplementary Fig.~\ref{fig:si_codes}b.
    The 160-gate mirror experiments use the shorter variant of Supplementary Fig.~\ref{fig:si_prep_488_shorter}.}
    \label{fig:si_prep_488}
\end{figure}

\begin{figure}[!htbp]
    \centering
    \includegraphics[width=\textwidth]{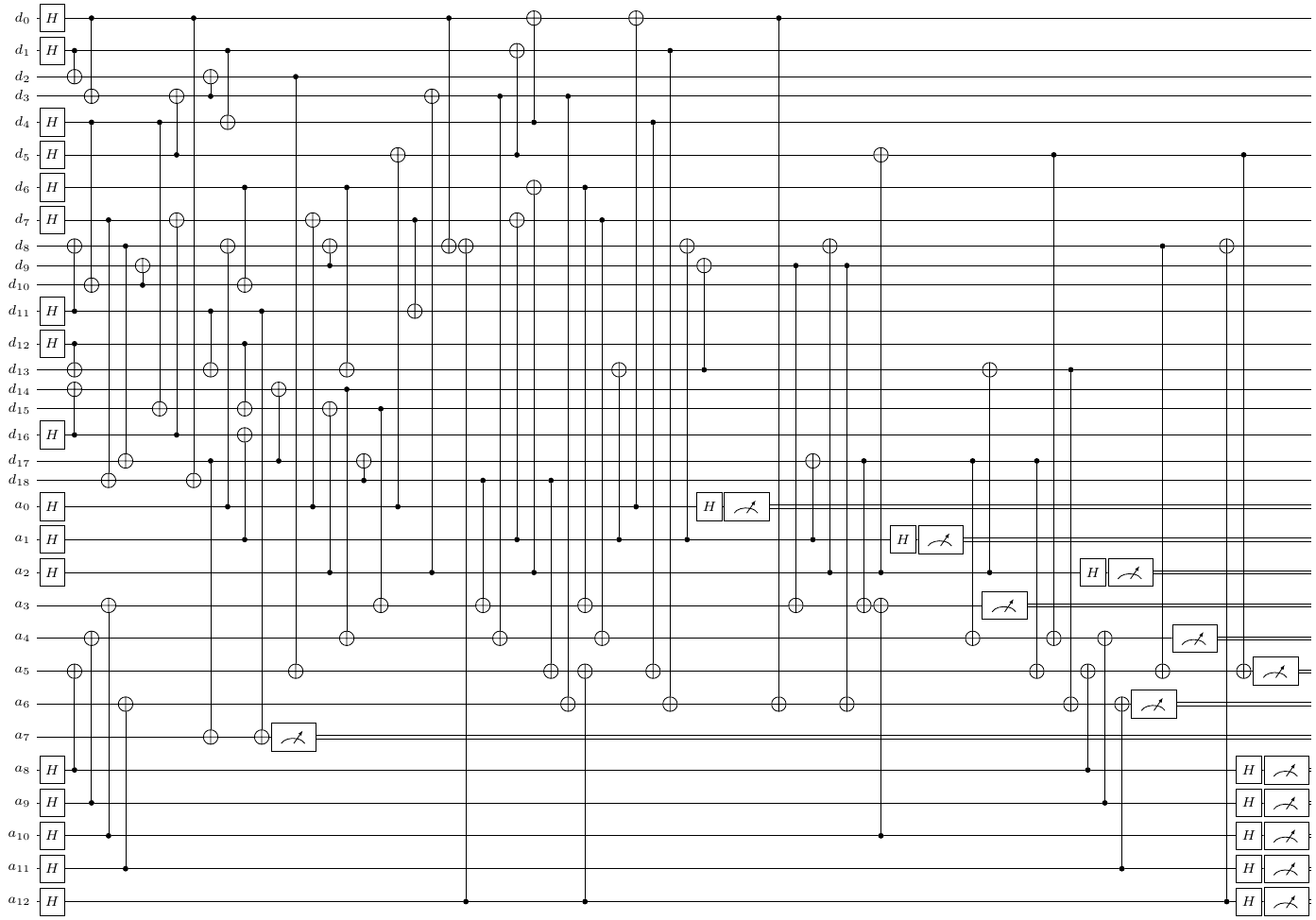}
    \caption{\textbf{$\ket{0}_L$ preparation for the $\qcode{19,1,5}$ 6.6.6 code.}
    We constructed this circuit with the method of Ref.~\cite{criger_ilp_state_preparation_2026}.
    It interleaves the non-fault tolerant encoding of the logical $\ket{0}$ with checks on 13 ancillas $a_0,\dots,a_{12}$ and uses 76 CNOT gates.
    Data qubits $d_0,\dots,d_{18}$ follow the labels of Supplementary Fig.~\ref{fig:si_codes}c.}
    \label{fig:si_prep_666}
\end{figure}

The distance-5 fault tolerant stabilizer states are constructed using the integer-linear-programming approach in Ref.~\cite{criger_ilp_state_preparation_2026}, which needs 53 and 76 CNOT gates for the 4.8.8 and 6.6.6 codes.
For comparison, the satisfiability-based constructions of Peham \textit{et al.}~\cite{peham_state_preparation_2025} need 71 and 120.
The 4.8.8 circuit is the $\qcode{17,1,5}$ circuit of Ref.~\cite{criger_ilp_state_preparation_2026}.
Encoding circuit is interleaved with flag and syndrome checks in a single circuit that uses 9 ancillas for the 4.8.8 code and 13 for the 6.6.6 code.
Supplementary Figs.~\ref{fig:si_prep_steane}, \ref{fig:si_prep_488} and~\ref{fig:si_prep_666} show the preparation circuits, and Supplementary Fig.~\ref{fig:si_prep_counts} compares their CNOT counts and depths.

\begin{figure}[!htbp]
    \centering
    \includegraphics[width=\textwidth]{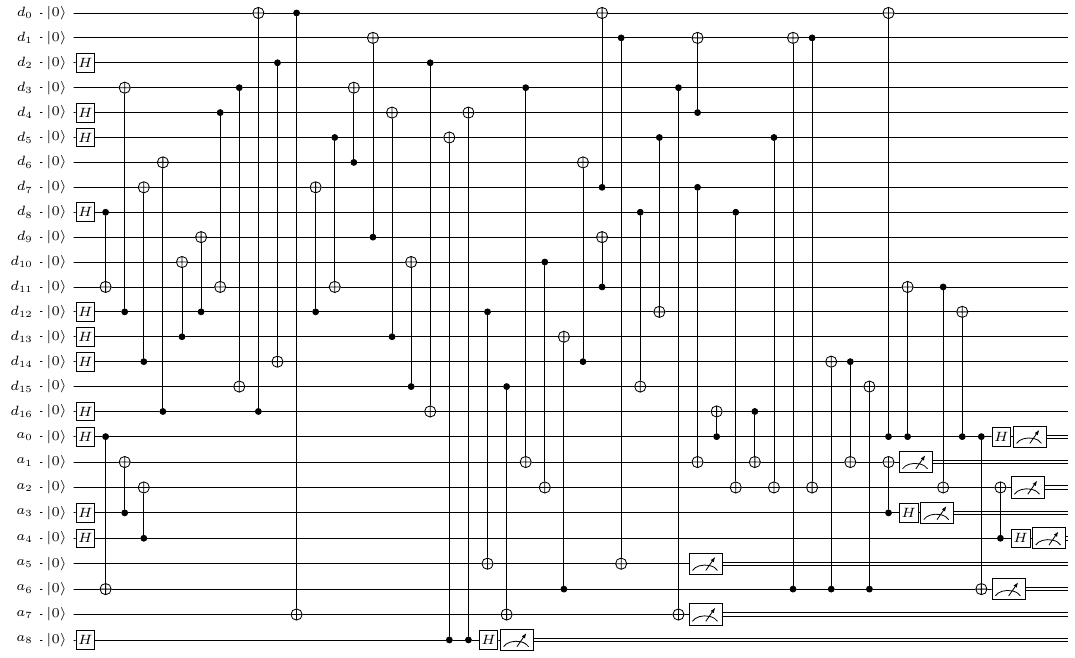}
    \caption{\textbf{Shorter verified $\ket{0}_L$ preparation for the $\qcode{17,1,5}$ 4.8.8 code.}
    The circuit has the same gates as Supplementary Fig.~\ref{fig:si_prep_488}.
    It differs only in that ancillas $a_0$ and $a_6$, which form a two-qubit cat state, now share the CNOT gates of one $X$-type verification check.
    This sharing reduces the circuit depth.
    Data-qubit labels follow Supplementary Fig.~\ref{fig:si_codes}b.}
    \label{fig:si_prep_488_shorter}
\end{figure}

During the experiments, we find a new fault tolerant $\ket{0}_L$ for the 4.8.8 code by moving four CNOT gates of a cat-state-assisted $X$ check from ancilla $a_0$ to $a_6$ (Supplementary Fig.~\ref{fig:si_prep_488_shorter}).
Splitting the check between the two ancillas, which already form a cat state, reduces the circuit depth without adding gates or qubits.
Both circuits use 17 data qubits and nine ancillas, with 53 CNOT gates, 16 Hadamard gates, and nine ancilla measurements.
In the 160-gate mirror experiments, the revised preparation was used for the initial logical state and for the three stabilizer resource states that precede the forward and inverse sequences.
The 40- and 80-gate experiments used the earlier circuit in Fig.~\ref{fig:si_prep_488}.

\section{Logical-memory experiments and decoding}
\label{sec:si_memory_decoding}

The memory experiments use the repeated Steane-style error correction.
They use the teleportation circuit of the $T$ gates, with stabilizer resource states in place of magic states.
Each shot prepares $\ket{0}_L$, $\ket{1}_L$, $\ket{+}_L$, or $\ket{-}_L$, applies 40 or 80 teleportations through alternating $\ket{+}_L$ and $\ket{0}_L$ resource states, and measures in the input basis.
Teleportation through $\ket{+}_L$ corrects $X$ errors, and teleportation through $\ket{0}_L$ corrects $Z$ errors.
Pauli corrections are tracked in software.
A shot fails if the corrected final state differs from the initial prepared state.

\begin{figure}[htbp]
\centering
\includegraphics[scale=1]{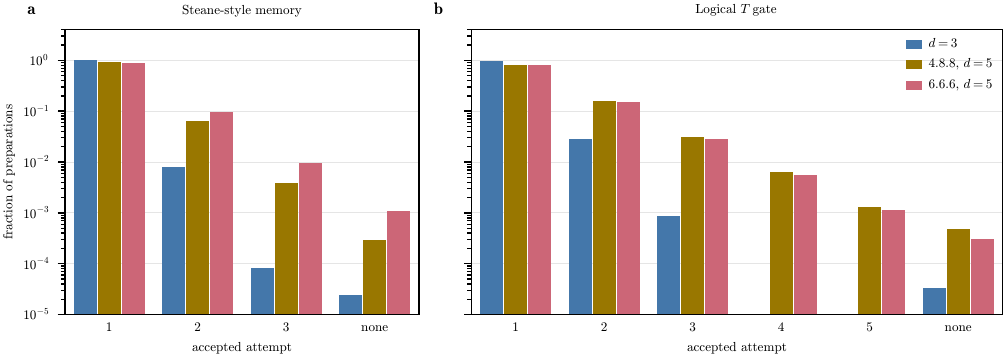}
\caption{\textbf{Preparation attempts on hardware.}
Each panel shows the fraction of preparations accepted at each attempt and the fraction that fail every allowed attempt (none).
\textbf{a}, Stabilizer states of the memory experiments.
\textbf{b}, Magic states of the SU(2) mirror experiments with 40, 80, and 160 $T$ gates.
Each preparation has at most three attempts, or five for magic states at distance 5.}
\label{fig:si_preparation_attempts}
\end{figure}

In the distance-3, 4.8.8, and 6.6.6 codes, 99.2\%, 93.2\%, and 89.4\% of the accepted resource states passed verification at the first attempt (Supplementary Fig.~\ref{fig:si_preparation_attempts}a).
In 6 of 4,000, 117 of 7,000 and 406 of 6,650 shots for the distance-3, 4.8.8 and 6.6.6 codes, respectively, a state preparation failed on all three attempts and the shot was aborted and  ended without a final outcome.
Every decoder uses the remaining 17,121 complete shots (Supplementary Table~\ref{tab:si_memory_decoder_failures}).
The infidelity per teleportation, $\epsilon$, is the number of failures divided by the number of teleportations in complete shots, pooled over 40 and 80 teleportations.

We decode all memory experiments offline with two decoders that approximate maximum-likelihood decoding in different ways.
Frontier~\cite{leverrier_frontier_2026} sums the probabilities of the most likely fault sets compatible with the syndromes and returns the most probable logical class.
Tesseract~\cite{beni_tesseract_2025} instead uses a pruned search for the single most likely fault set.
The global version of each decoder processes the complete record of a shot, and the windowed version decodes eight measured blocks at a time, keeps the corrections for the first two, and advances by two.
As a baseline, a per-block lookup table (LUT) decodes each syndrome on its own.

Frontier and Tesseract decode with a detector error model (DEM), which lists the faults of the circuit with their probabilities and the detectors and logical observable that each fault flips.
We generate one DEM for each code, input basis, and number of teleportations, all from the same circuit-level noise model.
Each DEM describes the accepted preparation attempts and the teleportations, rebuilt gate by gate, and every fault is propagated through this circuit with \texttt{Stim}~\cite{gidney_stim_2021}.
In this model, each single-qubit gate other than a Pauli gate is followed by depolarizing noise with probability $2.5\times10^{-5}$, and each two-qubit gate by two-qubit depolarizing noise with probability $8\times10^{-4}$.
Idling is modeled as dephasing: each two-qubit gate counts as one time step, after which every other qubit that has been prepared and not yet measured gets a $Z$ error with probability $3.9\times10^{-5}$.
State preparations and measurement outcomes are flipped with probability $8\times10^{-4}$.

Global Frontier finds 41 failures in the 3,994 complete shots of the distance-3 code, 29 in the 6,883 of the 4.8.8 code, and 30 in the 6,244 of the 6.6.6 code.
These give $\epsilon=17.1^{+2.9}_{-2.5}\times10^{-5}$, $7.4^{+1.5}_{-1.2}\times10^{-5}$, and $8.4^{+1.7}_{-1.4}\times10^{-5}$, and suppression factors $\Lambda_{3/5}^{\text{mem}}=2.32^{+0.63}_{-0.50}$ for the 4.8.8 code and $2.03^{+0.55}_{-0.43}$ for the 6.6.6 code.

\begin{figure}[htbp]
\centering
\includegraphics[scale=1]{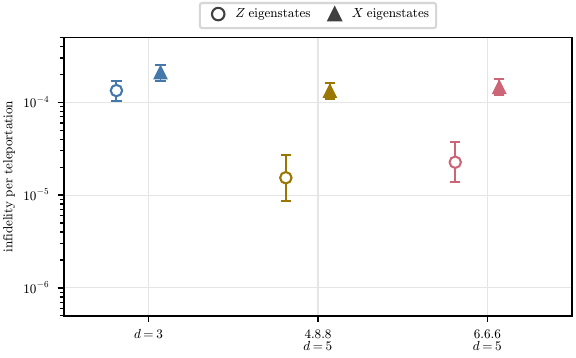}
\caption{\textbf{Basis-resolved logical-memory infidelity.}
Infidelity per teleportation for $Z$-eigenstate (open circles) and $X$-eigenstate (filled triangles) inputs in the distance-3, 4.8.8, and 6.6.6 codes, decoded with global Frontier.
Each rate is the number of failures divided by the number of teleportations in complete shots of that basis, pooled over the 40- and 80-teleportation experiments.
Error bars are one-sigma Wilson intervals.}
\label{fig:si_memory_basis}
\end{figure}

The improvement from distance 3 to distance 5 comes mainly from $Z$-eigenstate inputs (Supplementary Fig.~\ref{fig:si_memory_basis}).
For $Z$-basis inputs, global Frontier finds 16 failures in 1,994 shots of the distance-3 code, but only 3 in 3,427 shots of the 4.8.8 code and 4 in 3,105 shots of the 6.6.6 code.
For $X$-basis inputs, it finds 25 failures in 2,000 shots of the distance-3 code, 26 in 3,456 shots of the 4.8.8 code, and 26 in 3,139 shots of the 6.6.6 code.
The resulting suppression factors are $\Lambda_{3/5}^{\text{mem}}=9^{+7}_{-4}$ and $5.9^{+4.4}_{-2.5}$ for $Z$-basis inputs in the 4.8.8 and 6.6.6 codes, but only $1.58^{+0.51}_{-0.39}$ and $1.43^{+0.46}_{-0.35}$ for $X$-basis inputs.
Every decoder shows the same pattern (Supplementary Table~\ref{tab:si_memory_decoder_failures}).
At distance 5, most failures therefore come from logical $Z$ or $Y$ errors, which flip $X$-eigenstate inputs.
A plausible cause is dephasing of the data block while it idles during resource-state preparation.

\begin{figure}[htbp]
\centering
\includegraphics[scale=1]{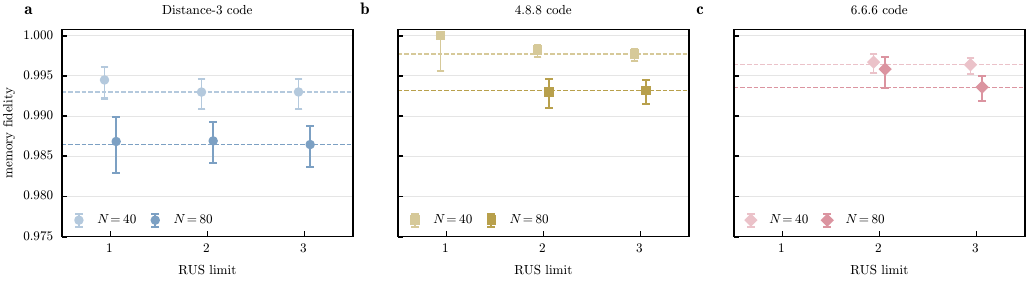}
\caption{\textbf{Logical-memory fidelity versus the RUS limit.}
Fraction of shots without a logical failure, decoded with global Frontier, among the complete shots in which every preparation succeeded within the RUS limit, for 40 and 80 teleportations.
These are the complete shots that a run with this limit would give.
The largest limit is the one used in the experiments, and dashed lines mark its fidelities.
Points at lower limits use subsets of the same shots and are therefore correlated.
Error bars are one-sigma Wilson intervals.}
\label{fig:si_memory_rus_limit}
\end{figure}

Idling also lengthens when a preparation is rejected, and the attempt limit removes the shots with the most rejected attempts.
A run with a lower limit $L$ executes the same operations as our runs until a preparation is rejected for the $L$-th time.
The complete shots in which every preparation succeeded within $L$ attempts are therefore exactly the complete shots of a run with limit $L$.
Their fidelity agrees with that of all complete shots within the statistical uncertainty (Supplementary Fig.~\ref{fig:si_memory_rus_limit}).
The shots that needed a third attempt contain 1 failure in 10 shots of the distance-3 code, 8 in 1,349 shots of the 4.8.8 code, and 17 in 2,607 shots of the 6.6.6 code, compared with 0.1, 6.5, and 9.8 failures expected from the other shots of the same length.
The 6.6.6 excess corresponds to 1.3 standard deviations.

\begin{figure}[htbp]
\centering
\includegraphics[scale=1]{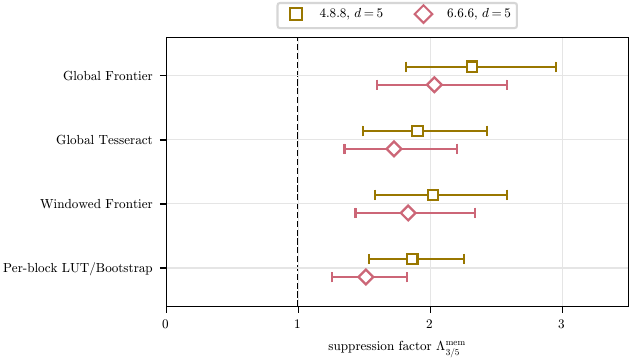}
\caption{\textbf{Memory suppression factor for each decoder.}
Suppression factor $\Lambda_{3/5}^{\text{mem}}$, the distance-3 infidelity per teleportation divided by the distance-5 infidelity, pooled over 40 and 80 teleportations.
Global Frontier and Tesseract use the complete record of each shot, windowed Frontier decodes eight blocks at a time, and the per-block LUT uses only the current syndrome.
On these memory records, the Bootstrap decoder makes the same corrections as the per-block LUT.
Error bars are one-sigma conditional Wilson intervals.}
\label{fig:si_memory_decoder_suppression}
\end{figure}

\begin{figure}[htbp]
\centering
\includegraphics[scale=1]{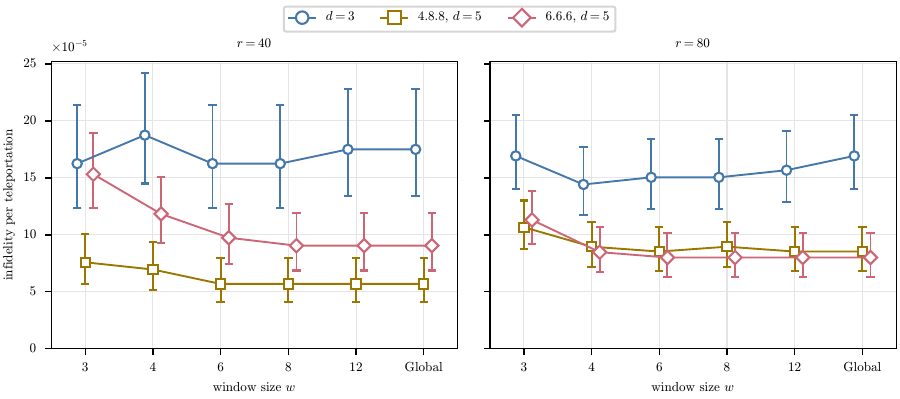}
\caption{\textbf{Logical-memory infidelity versus window size for Frontier.}
Infidelity per teleportation with windowed Frontier as a function of the number $w$ of measured blocks in each window, for $r=40$ (left) and $r=80$ (right) teleportations.
``Global'' denotes global Frontier.
Markers are offset horizontally for clarity.
Error bars are one-sigma Wilson intervals.}
\label{fig:si_memory_window_size}
\end{figure}

The distance-5 improvement holds for every decoder (Supplementary Fig.~\ref{fig:si_memory_decoder_suppression}).
The per-block LUT gives $\epsilon=24.2^{+3.4}_{-3.0}\times10^{-5}$, $13.0^{+1.9}_{-1.7}\times10^{-5}$, and $16.0^{+2.3}_{-2.0}\times10^{-5}$ in the distance-3, 4.8.8, and 6.6.6 codes.
Frontier and Tesseract differ by at most five failures per dataset.
Windowed decoding stays close to global decoding.
With windowed Frontier, the total number of failures falls from 123 with windows of three measured blocks to 105 with four and 97 with six.
It then stays at 97 and 98 with eight and twelve, compared with 100 for global Frontier (Supplementary Fig.~\ref{fig:si_memory_window_size}).

\begin{figure}[htbp]
\centering
\includegraphics[scale=1]{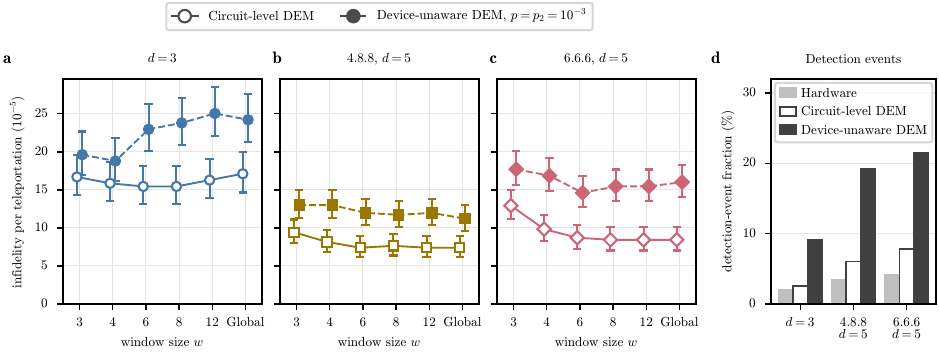}
\caption{\textbf{Circuit-level and device-unaware DEMs.}
\textbf{a}--\textbf{c}, Infidelity per teleportation of the distance-3 (\textbf{a}), 4.8.8 (\textbf{b}), and 6.6.6 (\textbf{c}) codes with windowed and global Frontier versus the number $w$ of measured blocks in each window, pooled over 40 and 80 teleportations.
Open markers and solid lines use the circuit-level DEM, and filled markers and dashed lines use the device-unaware DEM with $p=p_2=10^{-3}$.
Error bars are one-sigma Wilson intervals.
\textbf{d}, Fraction of stabilizer detectors with a detection event, measured in the complete hardware shots (light grey) and predicted by the circuit-level DEM (open bars) and the device-unaware DEM (dark grey).}
\label{fig:si_memory_dem_comparison}
\end{figure}

The failure counts also depend on the DEM.
We decoded every shot again with a device-unaware DEM, which does not model the circuits of the experiment and sets every error probability to $10^{-3}$.
In this model, each block is prepared without error and then undergoes a CSS code-capacity channel in which every single-qubit $X$, $Y$, or $Z$ error and every two-qubit error $X_aZ_b$ with $a\neq b$ occurs independently with probability $p=10^{-3}$.
Each physical two-qubit gate of the transversal gates between consecutive blocks is followed by a two-qubit depolarizing channel with total error probability $p_2=10^{-3}$.
The model has no measurement, idling, or single-qubit-gate errors and no verification detectors, and we generated it with \texttt{Stim}~\cite{gidney_stim_2021}.
With this DEM, global Frontier finds 58, 44, and 57 failures in the distance-3, 4.8.8, and 6.6.6 codes, compared with 41, 29, and 30 with the circuit-level DEM (Supplementary Fig.~\ref{fig:si_memory_dem_comparison}a--c).
Longer windows do not reduce the failures: windowed Frontier gives between 154 and 162 failures in total for every window size.
The device-unaware DEM predicts detection-event fractions of 9.1\%, 19.2\%, and 21.4\% in the three codes, whereas the hardware data give 2.0\%, 3.5\%, and 4.1\% and the circuit-level DEM predicts 2.6\%, 6.1\%, and 7.8\% (Supplementary Fig.~\ref{fig:si_memory_dem_comparison}d).

\begin{table}[ht]
\centering
\small
\caption{\textbf{Logical-memory failures.}
Failures of each decoder for each code and number of teleportations, with the $Z$- and $X$-basis contributions in parentheses.
Windowed decoders use windows of eight blocks.
The last three rows give the numbers of complete shots.
Over both numbers of teleportations, we executed 4,000 distance-3, 7,000 4.8.8, and 6,650 6.6.6 shots, including those that ended without a final outcome.}
\label{tab:si_memory_decoder_failures}
\setlength{\tabcolsep}{5pt}
\begin{tabular}{lrrrrrr}
\toprule
& \multicolumn{2}{c}{Distance-3} & \multicolumn{2}{c}{4.8.8} & \multicolumn{2}{c}{6.6.6} \\
\cmidrule(lr){2-3}\cmidrule(lr){4-5}\cmidrule(lr){6-7}
Decoder & 40 & 80 & 40 & 80 & 40 & 80 \\
\midrule
Global Frontier & 14 (7+7) & 27 (9+18) & 9 (1+8) & 20 (2+18) & 13 (3+10) & 17 (1+16) \\
Global Tesseract & 14 (6+8) & 22 (9+13) & 10 (1+9) & 21 (2+19) & 14 (4+10) & 17 (2+15) \\
Windowed Frontier & 13 (6+7) & 24 (10+14) & 9 (1+8) & 21 (2+19) & 13 (3+10) & 17 (1+16) \\
Windowed Tesseract & 14 (6+8) & 23 (10+13) & 10 (1+9) & 21 (2+19) & 14 (4+10) & 19 (3+16) \\
Per-block LUT/Bootstrap & 22 (12+10) & 36 (17+19) & 17 (4+13) & 34 (6+28) & 29 (8+21) & 28 (6+22) \\
\midrule
Complete $Z$ shots & 998 & 996 & 1,976 & 1,451 & 1,786 & 1,319 \\
Complete $X$ shots & 1,002 & 998 & 1,977 & 1,479 & 1,805 & 1,334 \\
Complete shots & 2,000 & 1,994 & 3,953 & 2,930 & 3,591 & 2,653 \\
\bottomrule
\end{tabular}
\end{table}

\section{Magic-state preparation circuits}
\label{sec:si_ai_optimization}

\subsection{Design goal and multi-agent search}

Efficient logical $T$ gates need magic-state preparations with both a low logical infidelity and a high acceptance probability.
The acceptance probability matters because the hardware has too few qubits to prepare magic states in advance, so each one is prepared when the gate needs it.
A rejected attempt must then be repeated while the data block idles and dephases (Supplementary Section~\ref{sec:si_t_state}).
For a given noise model, we therefore search for circuits that combine a high acceptance probability with a low logical infidelity.

\begin{figure}[htbp]
\centering
\includegraphics[scale=1]{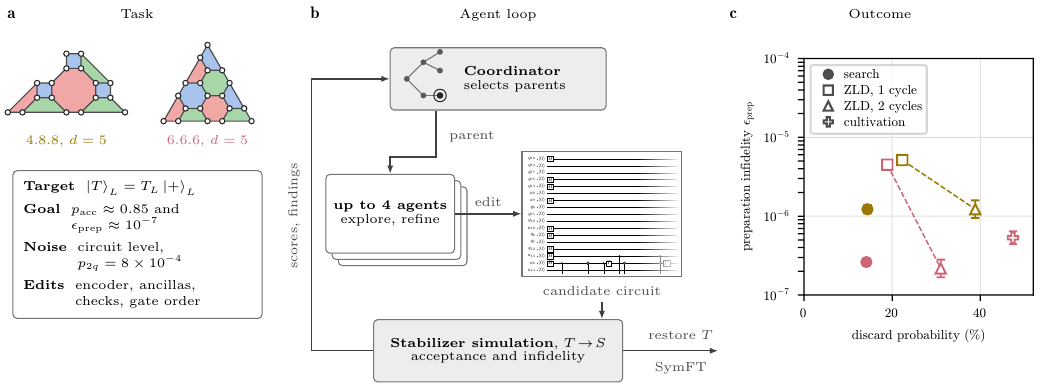}
\caption{\textbf{Multi-agent search for verified logical magic-state preparations.}
\textbf{a}, Task given to the agents: prepare $\ket{T}_L=T_L\ket{+}_L$ in the distance-5 4.8.8 or 6.6.6 color code with an acceptance probability $p_{\mathrm{acc}}$ of at least about 0.85 and a logical infidelity $\epsilon_{\mathrm{prep}}$ of $10^{-7}$ under the noise model of Supplementary Section~\ref{sec:si_noise_model}. 
The agents may change the encoder, the number of ancilla qubits, the flags for the fault tolerant checks, and the gate order.
\textbf{b}, Search loop. 
The coordinator chooses the parent of each new agent from earlier candidates, and at most four agents run at a time. 
Exploratory agents try new structures, and refinement agents make local changes. 
 A fixed simulation program, not an agent, scores each candidate with every $T$ and $T^\dagger$ replaced by $S$ and $S^\dagger$. 
 It first checks without noise that the circuit prepares the target state with the expected outcomes, and then samples the circuit with noise. 
 The resulting acceptance and infidelity, together with the findings recorded by the agents, guide the choice of later parents. Selected candidates are sampled again with SymFT~\cite{symft_2026}, with their $T$ and $T^\dagger$ gates restored.
\textbf{c}, Preparation infidelity $\epsilon_{\mathrm{prep}}$ versus discard probability, simulated with $T$ gates. 
The points are the distance-5 points of Supplementary Fig.~\ref{fig:si_t_gate_results}a. Filled circles are the optimized preparations used on hardware. 
Open squares and triangles, joined by dashed lines, are ZLD with one and two verification cycles, and the open plus is our 6.6.6 version of cultivation~\cite{gidney_magic_2024}. 
 Error bars are one-sigma Wilson intervals. }
\label{fig:si_ai_optimization}
\end{figure}

We run this search with the SwarmResearch approach~\cite{virk_swarmresearch_2026} (Supplementary Fig.~\ref{fig:si_ai_optimization}).
Large language model agents, instances of Claude Opus~5.5, repeatedly modify a starting circuit, and a fixed simulation program scores every candidate.
A coordinating agent starts exploratory agents, which try structural changes, and refinement agents, which improve an existing candidate, with at most four agents running at a time.
Each agent works in its own version-controlled copy of the search code and starts from the circuit and the recorded findings of a parent candidate.
A refinement agent also continues from a copy of the session of the agent that produced its parent.
To keep the scoring fast, every $T$ and $T^\dagger$ gate is replaced by $S$ and $S^\dagger$ during the search, so that candidates can be simulated with stabilizer methods.
After the search, we simulate the resulting circuits again with their $T$ and $T^\dagger$ gates restored, under the noise model of Supplementary Section~\ref{sec:si_noise_model}.
The search produced families of circuits with different trade-offs between acceptance probability and logical infidelity.

\subsection{Noise model and figures of merit}
\label{sec:si_noise_model}

All magic-state simulations use one circuit-level noise model.
One- and two-qubit gates are followed by depolarizing errors with probabilities $2.5\times10^{-5}$ and $8\times10^{-4}$, respectively.
Every qubit is reset before its first use and before any reuse after a measurement, and each reset leaves an $X$ error with probability $8\times10^{-4}$.
Each measurement outcome is flipped with probability $10^{-6}$, and measurement-conditioned Pauli gates, which only cultivation uses, are noiseless.
Every operation takes one layer.
A qubit that waits for $g$ layers, either between two operations or after its last operation until the end of the circuit, gets a $Z$ error with probability $\min(1/2,1.89\times10^{-4}g)$.
The gate, initialization, and idling error rates are those of the memory detector error models (Supplementary Section~\ref{sec:si_memory_decoding}), whereas the measurement error is optimistic compared with the $8\times10^{-4}$ used there.
Transport and hardware timing are not modeled.
We sample all circuits with SymFT~\cite{symft_2026}, using the actual $T$ and $T^\dagger$ gates.
The preparation infidelity of the 6.6.6 circuit used on hardware comes from the evaluator of the search, which also applies the idling error to qubits during single-qubit gates.

\begin{figure}[t]
\centering
\includegraphics[scale=1]{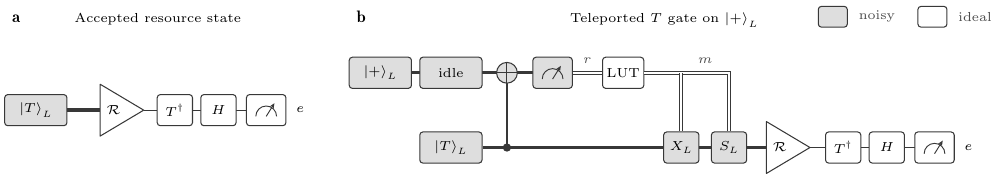}
\caption{\textbf{Simulated benchmarks of the resource state and the teleported $T$ gate.} Shaded regions are noisy and white are ideal. 
Thick lines carry an encoded block, and thin lines carry the logical qubit returned by the ideal recovery $\mathcal R$ (triangle), an inverse encoder followed by a lookup-table correction (Eq.~\eqref{eq:si_t_prep_metric}). 
\textbf{a}, The resource state $\ket{T}_L$ is recovered and tested with $T^\dagger$, $H$, and a computational-basis measurement. 
The outcome $e=1$ is a failure and occurs with probability $\epsilon_{\mathrm{prep}}$.
\textbf{b}, The input $\ket{+}_L$ idles while $\ket{T}_L$ is prepared on a second block.
A logical CNOT controlled by the resource block targets the input block. An ideal lookup table (LUT) decodes the noisy readout $r$ of the input block into the logical outcome $m$, which conditions the $X_L$ and $S_L$ corrections on the resource block. 
The output is recovered and tested as in \textbf{a}, and $e=1$ occurs with probability $\epsilon_{T,+}$.}
\label{fig:si_t_sim_protocols}
\end{figure}

For an accepted attempt, an ideal inverse encoder maps the logical state onto one qubit and the stabilizer eigenvalues onto the other qubits of the block.
Ideal $Z$ measurements of these qubits give the full syndrome, which the lookup-table decoder of the code turns into a logical Pauli correction.
Together, these steps form the recovery map $\mathcal R$.
We then test the logical qubit by applying $T^\dagger$ and $H$ and measuring $Z$ (Supplementary Fig.~\ref{fig:si_t_sim_protocols}a).
With $A_T$ the acceptance event and $\rho_{A_T}$ the accepted ensemble, the preparation infidelity and the acceptance probability are
\begin{equation}
\epsilon_{\mathrm{prep}}=1-\operatorname{Tr}\!\left[\Pi_T\,\mathcal R(\rho_{A_T})\right],
\qquad
\Pi_T=\ket{T}\!\bra{T},\qquad \ket{T}=T\ket{+},
\qquad
p_{\mathrm{acc}}=\Pr(A_T).
\label{eq:si_t_prep_metric}
\end{equation}
We report the discard probability $1-p_{\mathrm{acc}}$, the fraction of preparation attempts that are rejected.

Because the data block idles while a resource state is prepared, we also simulate one teleported $T$ gate (Supplementary Fig.~\ref{fig:si_t_sim_protocols}b).
The input $\ket{+}_L$ is prepared directly in the $X$ basis, which makes it sensitive to dephasing.
It idles on one block while $\ket{T}_L$ is prepared on a second block, for the depth $D_{\mathrm{res}}$ of one preparation attempt (Supplementary Table~\ref{tab:si_t_sim_resources}), so a deeper preparation means more idling.
A logical CNOT, controlled by the resource block, then targets the input block.
An ideal lookup table decodes the noisy logical readout of the input block into an outcome $m$, which conditions the $X_L$ and $S_L$ corrections on the resource block.
The output is recovered and tested in the same way as the resource state.
The simulated gate infidelity $\epsilon_{T,+}$ is the probability of failure when both preparations are accepted.

\subsection{Circuits}
\label{sec:si_t_prep_hardware}

We use three $T$ state preparation circuits on hardware.
All three circuits check the logical magic-state axis $W_L=T_LX_LT_L^\dagger$, whose $+1$ eigenstate is $\ket{T}_L$.
The distance-3 circuit \cite{perlin_fault-tolerant_2026} is given in Supplementary Fig.~\ref{fig:si_steane_t_prep}.
It uses  five ancilla flag measurements to ensure fault tolerance \cite{perlin_fault-tolerant_2026}.
One ancilla flags encoder faults, two form a Bell pair that checks $W_L$, and two measure a $Z$-type and an $X$-type weight-4 stabilizer.

\begin{figure}[htbp]
\centering
\includegraphics[scale=1]{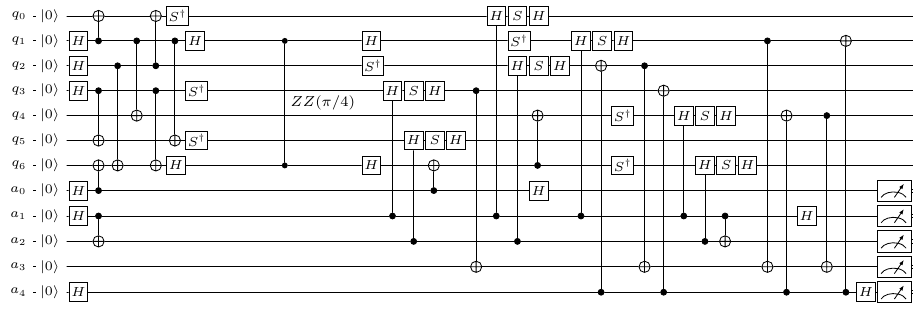}
\caption{\textbf{$\ket{T}_L$ preparation for the $\qcode{7,1,3}$ distance-3 code.} 
Circuit used on hardware. 
Data qubits $q_0,\dots,q_6$ and ancilla   qubits are $a_0,\dots,a_4$ . 
}
\label{fig:si_steane_t_prep}
\end{figure}

\begin{sidewaysfigure}[p]
\centering
\includegraphics[scale=1]{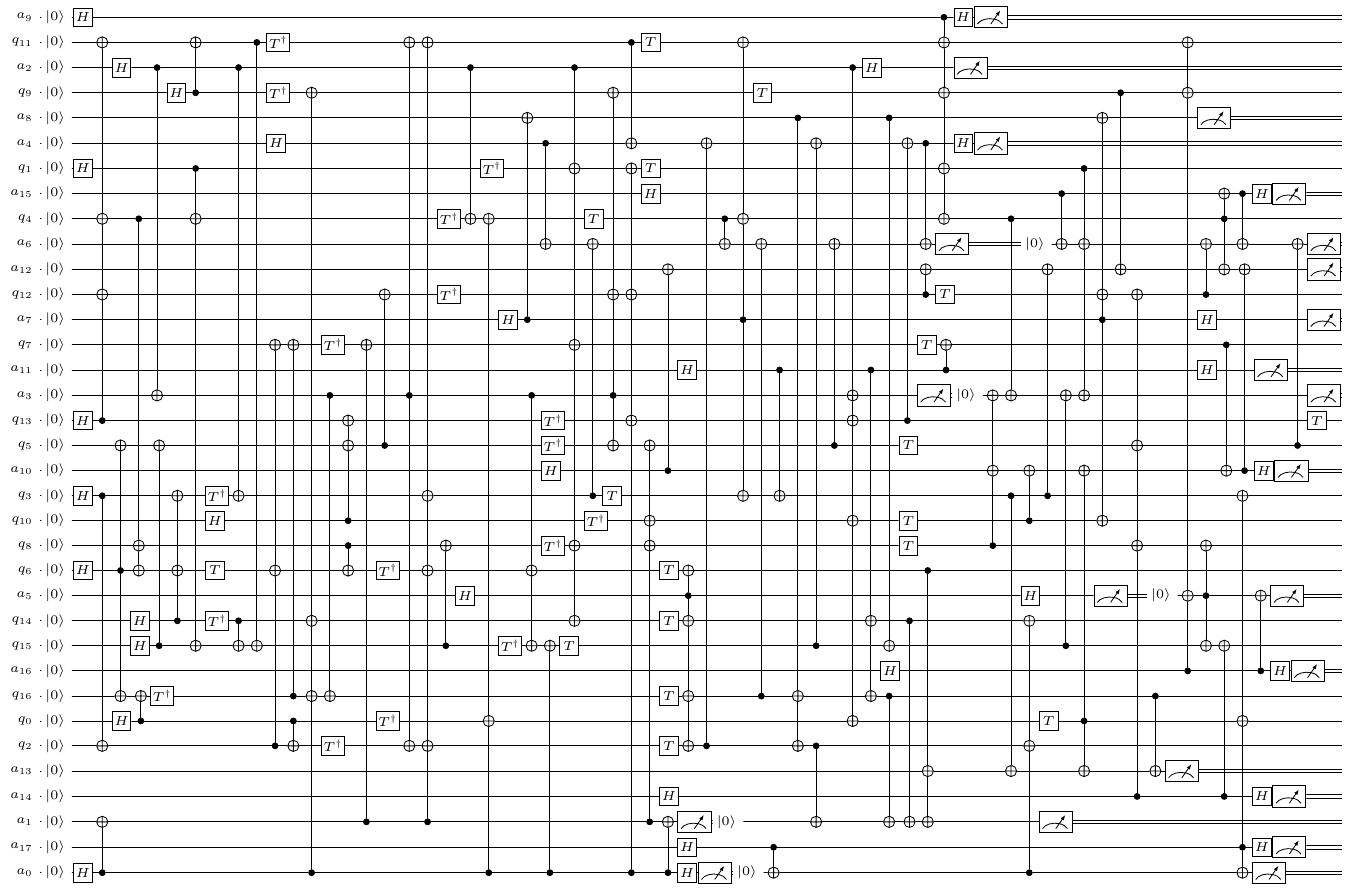}
\caption{\textbf{$\ket{T}_L$ preparation for the $\qcode{17,1,5}$ 4.8.8 code.} 
Circuit used on hardware. 
Labels $q_j$ denote the 17 data qubits and $a_j$ the 18 ancilla labels. 
A control dot joined to several targets is one CNOT per target.}
\label{fig:si_488_t_prep}
\end{sidewaysfigure}

\begin{sidewaysfigure}[p]
\centering
\includegraphics[width=\linewidth]{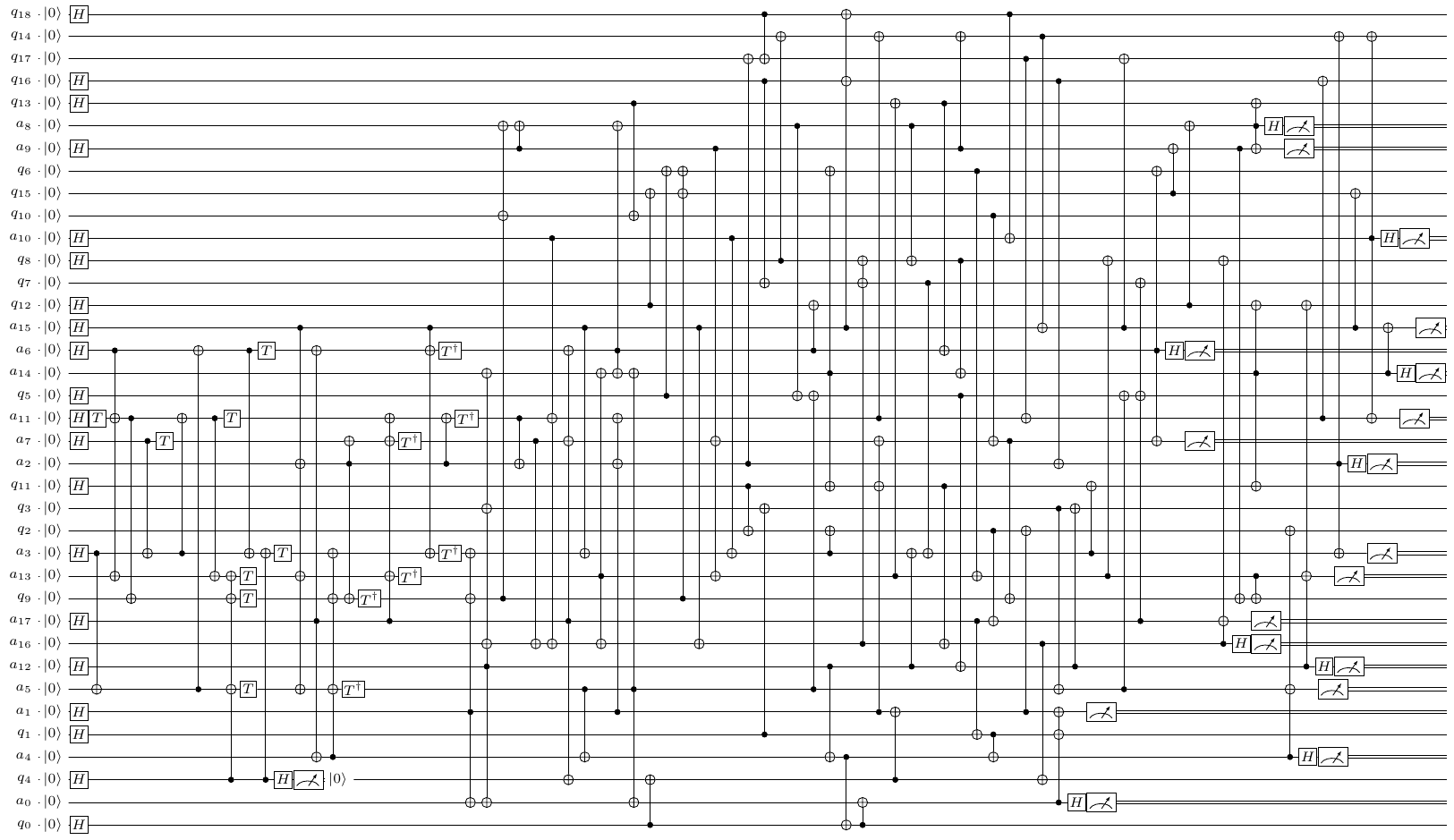}
\caption{\textbf{$\ket{T}_L$ preparation for the $\qcode{19,1,5}$ 6.6.6 code.} Circuit used on hardware. 
It verifies the magic state in a distance-3 block and then grows the block into the 6.6.6 code. 
Labels $q_j$ denote the 19 output data qubits and $a_j$ the 18 other qubits, all of which are measured. 
A control dot joined to several targets is one CNOT per target. 
}
\label{fig:si_666_t_prep}
\end{sidewaysfigure}

The 4.8.8 circuit given in Supplementary Fig.~\ref{fig:si_488_t_prep} encodes $T_L\ket{+}_L$ on 17 data qubits and verifies it with 23 flags on 18 ancilla qubits.
It repeats the $W_L$ measurement twice using two Bell pairs and the other other flags are stabilizer checks interleaved with the non fault tolerant encoding circuit for the logical $T$ state.

The 6.6.6 circuit (Supplementary Fig.~\ref{fig:si_666_t_prep}) works in two steps.
First, it encodes a physical $T$ state into a seven-qubit block of distance 3.
One ancilla measures an $X$-type stabilizer of this block, and two Bell pairs are coupled to the block to check $W_L$.
The Bell-pair qubits are not measured at this point; they hold the results of the two checks.
Second, twelve more qubits, including the four Bell-pair qubits, grow the block into the 19-qubit code, and CNOT gates transfer the state onto the output qubits.
The 18 ancilla qubits that are left behind are then measured.
These outcomes give every stabilizer of the code as well as the read out the two $W_L$ checks.

In simulation, we compare the distance-5 circuits with zero-level distillation (ZLD)~\cite{itogawa_zld_2024} in both codes and with magic-state cultivation~\cite{gidney_magic_2024} in the 6.6.6 code.
Supplementary Table~\ref{tab:si_t_sim_resources} lists the resources of all these circuits, with the distance-3 encoder as a reference.
Our 4.8.8 ZLD circuit prepares the magic state with a non-fault-tolerant encoder whose only non-Clifford gate is one physical $T$ gate, and then measures $W_L$.
A round of $Z$-type and then $X$-type stabilizer measurements follows, with a flagged pair of ancillas for each weight-4 face and a four-qubit cat state for the weight-8 face.
The two-cycle version repeats the $W_L$ check and both stabilizer rounds.
The 6.6.6 ZLD circuit has the same structure, adapted to the 19-qubit code and to superdense syndrome extraction~\cite{gidney_new_2023, lavasani_color_2026}.
A flagged two-qubit cat state checks $W_L$, and nine Bell pairs of ancillas measure the $X$- and $Z$-type stabilizers of all nine faces in one round.
In our version, data and ancilla qubits swap roles during this round, and we treat this swap as noiseless.
Compared with these ZLD circuits, the optimized circuits use different verification gadgets, fewer redundant checks, and a different order of commuting gates.

For a distance-5 , cultivation~\cite{gidney_magic_2024} injects $\ket{T}$ into a distance-3 color code and checks $W_L$.
It then grows the code to distance 5 with Bell pairs, measures the stabilizers in three superdense rounds~\cite{gidney_new_2023}, checks $W_L$ again, and finally grows the code into a larger surface code.
Our 6.6.6 version starts with the unitary injection circuit of Ref.~\cite{gidney_magic_2024}, which applies one physical $T$ gate and ends with one round of stabilizer measurements.
It skips the distance-3 check of $W_L$ and grows the code to distance 5 with the Bell-pair circuit of the same reference.
The growth leaves the $X$- and $Z$-type stabilizers of two faces undetermined, so two more Bell pairs measure them, and Pauli feed-forward sets them to $+1$.
We then check $W_L$ once, with a folded circuit adapted from Ref.~\cite{gidney_magic_2024}, and measure the stabilizers in three superdense rounds.
Data and ancilla qubits swap roles in each of these rounds, and we again treat these swaps as noiseless.

\begin{table}[htbp]
\centering
\small
\caption{\textbf{Simulated resource-state preparations.} 
Number of qubits, two-qubit gates $N_{2q}$,
$T$ gates $N_T$, measurements $N_M$, 
and depth $D_{\mathrm{res}}$ of each preparation.
$N_{2q}$ includes CNOT and controlled-$Z$ gates, and $N_T$ includes $T$ and $T^\dagger$ gates. $D_{\mathrm{res}}$ is the number of layers of one attempt, including the initialization resets. }
\label{tab:si_t_sim_resources}
\setlength{\tabcolsep}{6pt}
\begin{tabular}{llrrrrr}
\toprule
Code & Preparation & Qubits & $N_{2q}$ & $N_T$ & $N_M$ & $D_{\mathrm{res}}$ \\
\midrule
Distance-3 & Verified encoder & 12 & 29 & 15 & 5 & 29 \\
4.8.8 & ZLD, one cycle & 35 & 162 & 35 & 40 & 41 \\
 & ZLD, two cycles & 35 & 297 & 69 & 80 & 75 \\
 & Optimized encoder & 35 & 140 & 35 & 23 & 27 \\
6.6.6 & ZLD, one cycle & 37 & 138 & 39 & 21 & 44 \\
 & ZLD, two cycles & 37 & 245 & 77 & 42 & 73 \\
 & Optimized encoder & 37 & 143 & 15 & 19 & 24 \\
 & Cultivation & 41 & 423 & 39 & 90 & 97 \\
\bottomrule
\end{tabular}
\end{table}

\section{Numerical benchmarks of magic-state preparation}
\label{sec:si_t_state}

We compare the circuits of Supplementary Section~\ref{sec:si_t_prep_hardware} under the noise model of Supplementary Section~\ref{sec:si_noise_model}.
We first compare the prepared states and then their use in a teleported $T$ gate.
Finally, we show how the preparation infidelity of the hardware circuits scales with the physical error rate.

\subsection{Candidate preparations}

\begin{figure}[ht]
\centering
\includegraphics[scale=1]{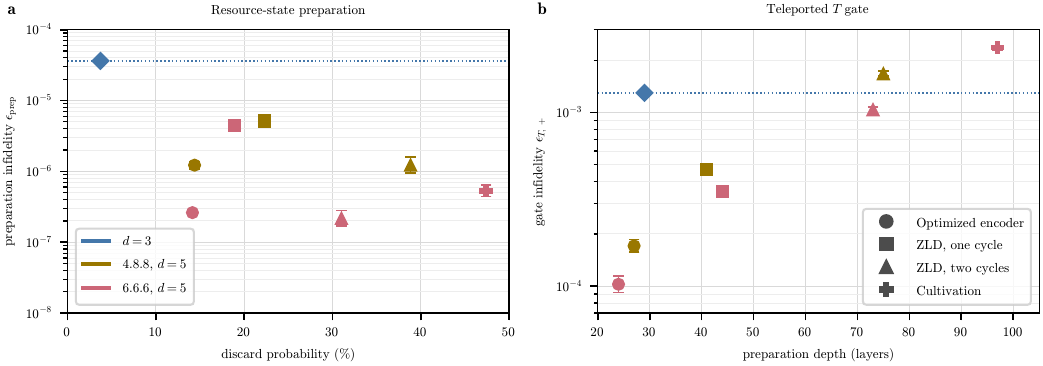}
\caption{\textbf{Simulated magic-state preparation and teleported $T$ gate.} 
The simulation have used the noise model in Supplementary Section~\ref{sec:si_noise_model},
with ideal recovery before the logical readout (Supplementary Fig.~\ref{fig:si_t_sim_protocols}).
 The distance-3 result is shown as a diamond, and the dotted line is given as a reference to compare the distance 5 simulations.
\textbf{a}, Logical state infidelity $\epsilon_{\mathrm{prep}}$ (Eq.~\eqref{eq:si_t_prep_metric}) versus discard probability $1-p_{\mathrm{acc}}$.
\textbf{b}, Gate infidelity $\epsilon_{T,+}$ of one teleported $T$ gate on a $\ket{+}_L$, versus the depth $D_{\mathrm{res}}$ of the resource-state preparation, for the same circuits as in \textbf{a}.
Error bars are one-sigma Wilson intervals.}
\label{fig:si_t_gate_results}
\end{figure}

The optimized 4.8.8 and 6.6.6 $T$ state preparations are the circuits used on hardware (Supplementary Figs.~\ref{fig:si_488_t_prep} and~\ref{fig:si_666_t_prep}).
They give $\epsilon_{\mathrm{prep}}=1.22^{+0.16}_{-0.14}\times10^{-6}$ and $2.62^{+0.15}_{-0.14}\times10^{-7}$ (one-sigma Wilson intervals) at discard probabilities of 14.38\% and 14.14\%, respectively.
In the distance-3 code, the preparation gives $3.62\times10^{-5}$ at a discard probability of 3.73\% (Supplementary Fig.~\ref{fig:si_t_gate_results}a).

For comparison, we simulate magic-state cultivation~\cite{gidney_magic_2024} in the 6.6.6 code under the same noise model.
For this state we have $\epsilon_{\mathrm{prep}}=5.32\times10^{-7}$ at a discard probability of 47.4\%, from 28 failures in 52,599,868 accepted shots.
Cultivation and our preparations check the same logical operator, $W_L=T_LX_LT_L^\dagger=(X_L+Y_L)/\sqrt2$.
However, the cultivation circuits  trade infidelity against at the cost of high discard probability~\cite{gidney_magic_2024}.
In contrast, the optimized preparations use the all-to-all connectivity of the hardware to verify the encoded state with Bell-pair measurements of $W_L$ and only the stabilizer checks retained by the automated search.
They reach a similar $\epsilon_{\mathrm{prep}}$ with about a third of the discard probability and at most a third of the preparation depth (Supplementary Table~\ref{tab:si_t_sim_resources}).
This is significant as the data qubits idles during the preparation of the logical $T$ state (Supplementary Fig.~\ref{fig:si_t_gate_results}b).

\subsection{Simulated teleported \texorpdfstring{$T$}{T} gate}

A better resource state does not always give a better gate, because the data block idles while the resource state is prepared in current hardware with limited qubits to use.
With the optimized distance-5 encoders, the gate infidelity $\epsilon_{T,+}$ of one teleported $T$ gate on $\ket{+}_L$ is $1.71\times10^{-4}$ in the 4.8.8 code and $1.03\times10^{-4}$ in the 6.6.6 code.
In the distance-3 code, it is $1.30\times10^{-3}$ (Supplementary Fig.~\ref{fig:si_t_gate_results}b).
The ZLD circuits show the cost of idling.
A second verification cycle lowers the preparation infidelity, but it lengthens the preparation from 41 to 75 layers in the 4.8.8 code and from 44 to 73 layers in the 6.6.6 code.
As a result, the gate infidelity rises from $4.71\times10^{-4}$ to $1.67\times10^{-3}$ and from $3.49\times10^{-4}$ to $1.04\times10^{-3}$, respectively.
While the input idles, each of its qubits dephases with probability $1.89\times10^{-4}$ per layer.
No error correction acts on the input while it idles, so the gain from a better resource state can be lost.
Cultivation shows the same effect.
With 97 preparation layers, it gives $\epsilon_{T,+}=2.36\times10^{-3}$.

\subsection{Physical-error scaling of the hardware circuits}

\begin{figure}[htbp]
\centering
\includegraphics[scale=1]{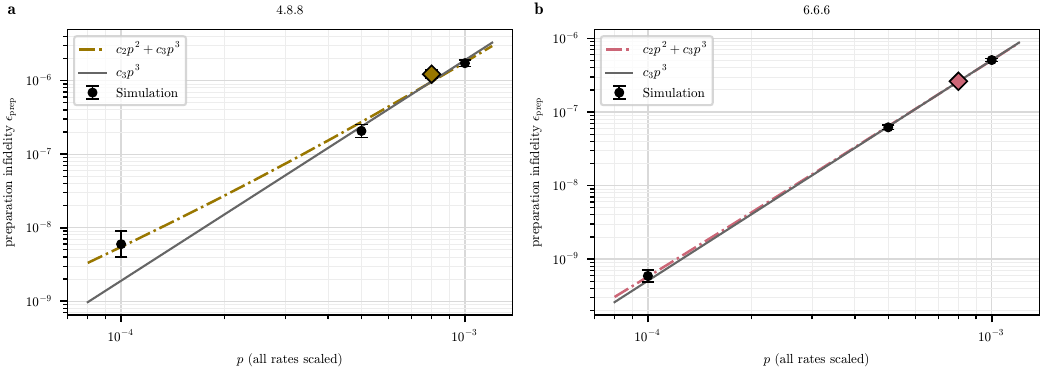}
\caption{\textbf{Physical-error scaling of the distance-5 magic-state preparations used on hardware.} 
 All rates of the noise model are scaled together, with $p$ the two-qubit depolarizing probability.  Colored diamonds mark the simulation at the two-qubit error probability estimated for the hardware, $p_0=8\times10^{-4}$, where every noise channel is at its reference rate. 
 Dash-dotted curves are mixed fits $c_2p^2+c_3p^3$, and solid curves are pure cubic fits $c_3p^3$. 
\textbf{a}, 4.8.8 preparation of Supplementary Fig.~\ref{fig:si_488_t_prep}. The mixed fit fixes $c_2=0.41$ from fault enumeration and gives $c_3=1.37\times10^3$. 
The pure cubic fit gives $c_3=1.9\times10^3$.
\textbf{b}, 6.6.6 preparation of Supplementary Fig.~\ref{fig:si_666_t_prep}. 
The free mixed fit gives $(c_2,c_3)=(0.008\pm0.012,497)$, and the pure cubic fit gives $c_3=508$.}
\label{fig:si_t_prep_scaling}
\end{figure}

At the reference two-qubit error probability $p_0=8\times10^{-4}$, the $\epsilon_{\mathrm{prep}}$ of both circuits is far below the infidelity per $T$ gate measured at distance 5.
The measured values are $\epsilon_T=3.46\times10^{-4}$ in the 4.8.8 code and $4.11\times10^{-4}$ in the 6.6.6 code (Supplementary Section~\ref{sec:si_t_sequence}).
When faults are injected into either circuit, no single fault causes a logical failure in an accepted attempt, but some pairs of faults do.
The preparation infidelity of each circuit therefore scales as $p^2$ at low noise, with a coefficient $c_2$ set by the failing pairs.
To see how strongly these pairs contribute, we scale all rates of the noise model together by $p/p_0$ (Supplementary Fig.~\ref{fig:si_t_prep_scaling}).
Between $p=10^{-4}$ and $10^{-3}$, the 6.6.6 preparation infidelity grows as $p^{2.97\pm0.08}$, as expected when most failures in accepted attempts require three faults.
In contrast, the 4.8.8 preparation infidelity falls more slowly at low $p$.
It follows $\epsilon_{\mathrm{prep}}\simeq0.41\,p^2+1.37\times10^3p^3$, whose quadratic term dominates below $p\simeq3\times10^{-4}$.

\section{Kickback tomography of the distance-3 magic state}
\label{sec:si_kickback}

Every teleported $T$ gate uses a freshly prepared magic state.
To characterize this state on its own, we apply kickback tomography (KT)~\cite{rosenfeld_cultivation_2025} to the distance-3 state $\ket{H}_L$,
which is Clifford-equivalent to $\ket{T}_L$.
This state is prepared by a flagged encoder with the same five flag measurements as the one used in the $T$-gate experiments.
KT measures the logical Hadamard operator, whose $+1$ eigenstate is the target,
\begin{equation}
\ket{H}_L=\cos(\pi/8)\ket{0}_L+\sin(\pi/8)\ket{1}_L,
\qquad
H_L=\frac{X_L+Z_L}{\sqrt{2}},
\qquad
H_L\ket{H}_L=\ket{H}_L,
\label{eq:si_kickback_h_state}
\end{equation}
which Rosenfeld \textit{et al.}~\cite{rosenfeld_cultivation_2025} denote by $\ket{T}=e^{-i\pi Y/8}\ket{0}$.
An ideal measurement of $H_L$ has outcomes $h=0,1$, with eigenvalues $(-1)^h$ and projectors
\begin{equation}
K_h=\frac{I+(-1)^hH_L}{2}.
\label{eq:si_kickback_projector}
\end{equation}
For a logical state $\rho_L$, the probability of $h=1$ is its infidelity to the target:
\begin{equation}
\epsilon_H=1-{}_L\!\langle H|\rho_L|H\rangle_L
=\frac{1-\operatorname{Tr}(H_L\rho_L)}{2}
=\Pr(h=1).
\label{eq:si_kickback_state_infidelity}
\end{equation}
Each wrong-sign outcome therefore records an error.
As a result, an infidelity $p$ can be resolved with a number of accepted shots of order $1/p$, rather than the $1/p^2$ needed to infer it from Pauli expectation values.

We prepare $\ket{H}_L$ with the flagged encoder of Ref.~\cite{perlin_fault-tolerant_2026} (Supplementary Fig.~\ref{fig:si_kickback_protocol}a), using the qubit labels of Supplementary Fig.~\ref{fig:si_codes}a.
Ancilla $a_0$ flags encoder faults, $a_1$ and $a_2$ perform a Bell-pair projection onto the Hadamard axis, and $a_3$ and $a_4$ measure $Z_1Z_2Z_3Z_4$ and $X_1X_2X_3X_4$.
The preparation is accepted when all five outcomes are 0.
The $\ket{T}_L$ preparation of the $T$-gate experiments (Supplementary Fig.~\ref{fig:si_steane_t_prep}) differs from this circuit only by single-qubit Clifford gates.

We then measure $H_L$ with a fresh Bell pair on ancillas $b_0$ and $b_1$, which together control a Hadamard gate on every data qubit (Supplementary Fig.~\ref{fig:si_kickback_protocol}b).
For a Hadamard eigenstate, the eigenvalue becomes the relative sign of the Bell pair.
Undoing the Bell-pair preparation and measuring both ancillas therefore gives the outcome $h$ and a flag $f$, with $f=0$ in the absence of faults.
The full sequence is
\begin{equation}
\mathrm{Prep}_{\ket{H}_L}\ \to\ V_1\ \to\ \mathrm{QED}_1\ \to\ V_2\ \to\ \mathrm{QED}_2\ \to\ M_Z^{\otimes7}
\label{eq:si_kickback_schedule}
\end{equation}
(Supplementary Fig.~\ref{fig:si_kickback_protocol}c).
Each stage $V_k$ measures $H_L$ twice.
Each quantum error-detection round $\mathrm{QED}_k$ measures all six stabilizer generators with fresh ancillas, without recovery.
A final transversal $Z$ readout gives the three $Z$-type face parities.

\begin{figure}[!htbp]
\centering
\includegraphics[width=\linewidth]{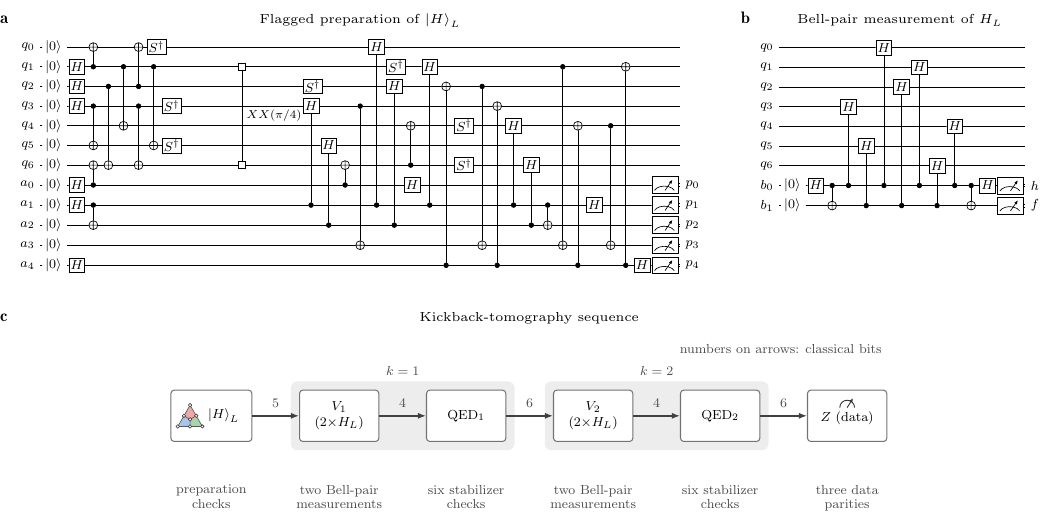}
\caption{\textbf{Preparation and kickback tomography of the logical Hadamard eigenstate.}
\textbf{a}, The distance-3 preparation used in the experiment. 
$q_0,\dots,q_6$ are the data qubits and  $a_0,\dots,a_4$ are the ancilla qubits.
\textbf{b},The Bell pair on ancillas $b_0$ and $b_1$ controls seven Hadamard gates, one on each data qubit. 
Undoing the Bell-pair preparation and measuring both ancillas gives a flag $f$ and the Hadamard-axis outcome $h$, which corresponds to eigenvalue $(-1)^h$.
\textbf{c}, Full sequence (Eq.~\eqref{eq:si_kickback_schedule}). 
Each stage $V_k$ measures $H_L$ twice with the circuit of \textbf{b} and is followed by a quantum error-detection round QED$_k$ of six stabilizer checks. 
The final transversal $Z$ readout of the data gives three $Z$-type face parities. 
 A shot is accepted if all checks pass and the four Hadamard-axis outcomes agree. 
 The fraction of accepted shots with eigenvalue $-1$ gives $p_{\mathrm{KT}}$, which includes errors of the tomography circuit.}
\label{fig:si_kickback_protocol}
\end{figure}

A shot is accepted when the five preparation outcomes, the four Bell-pair flags, the syndromes of both QED rounds, and the three final face parities are all zero, and the four Hadamard-axis outcomes agree.
We denote this event by $A$.
On accepted shots, the common outcome $o$ defines
\begin{equation}
p_{\mathrm{KT}}=\Pr(o=1\mid A),\qquad
\widehat p_{\mathrm{KT}}=\frac{n_{o=1,A}}{N_A}.
\label{eq:si_kickback_error}
\end{equation}
Accepted shots with $o=1$ are kept and counted as errors rather than discarded.
As in Ref.~\cite{rosenfeld_cultivation_2025}, we do not subtract tomography faults.
Therefore, $p_{\mathrm{KT}}$ is the infidelity of the whole accepted circuit, preparation and tomography together.
It equals the state infidelity of Eq.~\eqref{eq:si_kickback_state_infidelity} only for an ideal measurement.

Of 50,000 shots on Helios, 38,929 pass all checks, an acceptance of $(77.86\pm0.19)\%$ (one sigma).
None of the accepted shots returns the wrong eigenvalue (Supplementary Table~\ref{tab:si_kickback}).
Most rejected shots fail the syndrome checks of the two QED rounds.
For zero events in $N_A$ independent accepted shots, the exact one-sided 95\% upper confidence limit is
\begin{equation}
p_{\mathrm{KT}}^{95\%}=1-0.05^{1/N_A}
=7.695\times10^{-5}\qquad(N_A=38{,}929),
\label{eq:si_kickback_bound}
\end{equation}
which we quote as $p_{\mathrm{KT}}<7.7\times10^{-5}$.
The Helios emulator simulates the hardware with a circuit-level noise model.
On the emulator, 421,222 of 500,000 shots are accepted, and four of the accepted shots return the wrong eigenvalue.
These counts give $\widehat p_{\mathrm{KT}}=9.5^{+6.1}_{-3.7}\times10^{-6}$ (one-sigma Wilson interval), which is below the resolution of the hardware sample.

\begin{table}[t]
\centering
\small
\caption{\textbf{Cumulative acceptance in kickback tomography.} Number and fraction of shots that pass the listed conditions on hardware and on the Helios emulator. Each row adds its condition to those of the rows above it. The syndrome row includes both QED rounds. The next row includes all four Bell-pair flags and agreement of all four Hadamard-axis outcomes. Percentages are relative to all shots. Among the accepted shots, none of the hardware shots and four of the emulator shots return the wrong eigenvalue.}
\label{tab:si_kickback}
\setlength{\tabcolsep}{6pt}
\begin{tabular}{lrrrr}
\toprule
& \multicolumn{2}{c}{Hardware} & \multicolumn{2}{c}{Helios emulator} \\
\cmidrule(lr){2-3}\cmidrule(lr){4-5}
Conditions imposed & Shots & Fraction & Shots & Fraction \\
\midrule
None & 50,000 & 100\% & 500,000 & 100\% \\
Preparation checks & 47,971 & 95.94\% & 482,107 & 96.42\% \\
\quad + both QED syndromes & 40,131 & 80.26\% & 429,143 & 85.83\% \\
\quad + kickback flags and agreement & 39,401 & 78.80\% & 422,511 & 84.50\% \\
\quad + final data parities ($A$) & 38,929 & 77.86\% & 421,222 & 84.24\% \\
\bottomrule
\end{tabular}
\end{table}

Rosenfeld \textit{et al.}~\cite{rosenfeld_cultivation_2025} use KT to characterize the same state, prepared by injection and cultivation in a distance-3 color code on the superconducting Willow processor.
Liao \textit{et al.}~\cite{liao_magic_2026} and Garner \textit{et al.}~\cite{garner_early_2026} apply the same tomography on the IBM superconducting processor ibm\_phoenix (Supplementary Table~\ref{tab:si_kickback_comparison}).
All four experiments include tomography faults in the reported infidelity and all characterization checks in the retention.
Ref.~\cite{rosenfeld_cultivation_2025} reports an upper-bound estimate of $1(1)\times10^{-4}$ at about 8\% retention.
An uncertainty equal to the estimate corresponds to a single error event in about $10^4$ shots.
With a one-sigma Wilson interval, this gives $1.0^{+1.6}_{-0.6}\times10^{-4}$.
Ref.~\cite{liao_magic_2026} reports six error events in 300,462 retained shots at 25.0\% retention.
With a one-sigma Wilson interval, this gives $2.0^{+1.0}_{-0.7}\times10^{-5}$.
Ref.~\cite{garner_early_2026} reports ten error events in 71,060 retained shots at 14.2\% retention.
With a one-sigma Wilson interval, this gives $1.4^{+0.5}_{-0.4}\times10^{-4}$.
The tomography circuit in that experiment has distance two.
Our flagged preparation gives $p_{\mathrm{KT}}<7.7\times10^{-5}$ at 77.86\% retention.

\begin{table}[t]
\centering
\small
\caption{\textbf{Comparison of distance-3 kickback-tomography experiments.} The rows list the platform, preparation, axis measurement, logical-state infidelity, and final retention of each experiment. All four protocols include tomography faults. They estimate the infidelity of the same Hadamard eigenstate from a Hadamard-axis measurement, except that Ref.~\cite{garner_early_2026} measures the Clifford-equivalent state $T_L\ket{+}_L$ along its own axis.  The cultivation infidelities are one-sigma Wilson intervals for one error event in about $10^4$ shots~\cite{rosenfeld_cultivation_2025}, six in 300,462 shots~\cite{liao_magic_2026} and ten in 71,060 shots~\cite{garner_early_2026}. 
Our hardware infidelity is a one-sided 95\% limit. None of these values is the infidelity of an isolated logical $T$ gate.}
\label{tab:si_kickback_comparison}
\setlength{\tabcolsep}{4pt}
\renewcommand{\arraystretch}{1.15}
\newcommand{\ktlabel}[1]{\parbox[t]{0.14\linewidth}{\raggedright #1\strut}}
\newcommand{\ktentry}[1]{\parbox[t]{0.19\linewidth}{\raggedright #1\strut}}
\begin{tabular}{lllll}
\toprule
& \ktentry{Rosenfeld \textit{et al.}~\cite{rosenfeld_cultivation_2025}} & \ktentry{Liao \textit{et al.}~\cite{liao_magic_2026}} & \ktentry{Garner \textit{et al.}~\cite{garner_early_2026}} & \ktentry{This work} \\
\midrule
\ktlabel{Platform} & \ktentry{Superconducting Willow} & \ktentry{Superconducting ibm\_phoenix} & \ktentry{Superconducting ibm\_phoenix} & \ktentry{Trapped-ion Helios} \\
\ktlabel{Preparation} & \ktentry{Injected state followed by cultivation} & \ktentry{Injected state followed by cultivation, without encoder flags} & \ktentry{Injected state followed by cultivation, in a layout shared with lattice surgery} & \ktentry{Flagged encoder with $R_{XX}(\pi/4)$ and Hadamard projection} \\
\ktlabel{Axis measurement} & \ktentry{Basis rotations, folded parity, and time-reversed double check} & \ktentry{As Ref.~\cite{rosenfeld_cultivation_2025}, with one stabilizer round fewer} & \ktentry{Two cultivation checks of Ref.~\cite{gidney_magic_2024} with agreeing signs; tomography distance two} & \ktentry{Bell pair controlling seven physical Hadamards; four verification repetitions} \\
\ktlabel{KT logical-state infidelity} & \ktentry{$1.0^{+1.6}_{-0.6}\times10^{-4}$ upper-bound estimate, one error event} & \ktentry{$2.0^{+1.0}_{-0.7}\times10^{-5}$ upper-bound estimate, six error events} & \ktentry{$1.4^{+0.5}_{-0.4}\times10^{-4}$ upper-bound estimate, ten error events} & \ktentry{$p_{\mathrm{KT}}<7.7\times10^{-5}$, one-sided 95\% binomial limit} \\
\ktlabel{Final retention} & \ktentry{Approximately 8\%} & \ktentry{25.0\%} & \ktentry{14.2\%} & \ktentry{77.86\%} \\
\bottomrule
\end{tabular}
\end{table}

\section{Experimental logical \texorpdfstring{$T$}{T}-gate sequences}
\label{sec:si_t_sequence}

We use SU(2) mirror circuits on Helios to measure the errors accumulated during repeated logical $T$ and $T^\dagger$ gates.
Every gate uses a fresh accepted magic state, prepared with the circuits of Supplementary Section~\ref{sec:si_t_prep_hardware}.
The Bootstrap decoder (Methods) chooses the correction of each gate during execution.

\subsection{Mirror protocol}

For a mirror circuit containing $N_T$ non-Clifford gates, we draw $m_T=N_T/2$ independent random bits during hardware execution.
Each bit selects $T$ or $T^\dagger$ with equal probability.
The forward sequence implements
\begin{equation}
  U=(G_{m_T}H)\cdots(G_2H)(G_1H).
\end{equation}
The inverse $U^\dagger$ reverses the gate order, exchanges $T$ and $T^\dagger$, and applies a logical $H$ immediately before and after this reversed sequence.
Thus $N_T$ counts the non-Clifford gates in both halves of the mirror.

Each shot prepares an input drawn uniformly from $\ket{0}_L$, $\ket{1}_L$, $\ket{+}_L$, and $\ket{-}_L$.
Before the forward sequence, the block is teleported through one stabilizer resource state in the distance-3 code or through two in either distance-5 code.
These teleportations supply the earlier syndromes needed for the first conditional phase correction.
One further stabilizer-state teleportation precedes the inverse sequence.
After the inverse, we measure the final block in the input basis.
A shot fails if the decoded outcome differs from the prepared value.

\subsection{Hardware results}

We apply 40-, 80-, and 160-gate mirror circuits in all three codes, and 320-, 640-, and 1000-gate circuits in the 6.6.6 code.
Supplementary Table~\ref{tab:si_hardware_mirrors} lists the executed shots, the completed shots, and the logical failures.
For $e$ failures in $n$ complete shots, $F_{\mathrm{mirror}}=1-e/n$.
We obtain the entanglement infidelity per $T$ gate, $\epsilon_T$, by fitting $F_{\mathrm{mirror}}=1/2+A(1-4\epsilon_T/3)^{N_T}$ (Methods).

Supplementary Fig.~\ref{fig:si_preparation_attempts} shows the attempt at which each resource state is accepted on hardware.
The acceptance probabilities per attempt of the magic states in the distance-3, 4.8.8, and 6.6.6 codes are 0.971, 0.804, and 0.810.
In simulation, the corresponding rates are 0.963, 0.856, and 0.859 (Supplementary Section~\ref{sec:si_t_state}).
For the stabilizer states in the memory experiments, the acceptance probabilities per attempt are 0.992, 0.932, and 0.893 for the distance-3, 4.8.8, and 6.6.6 codes respectively.

\begin{figure}[htbp]
\centering
\includegraphics[scale=1]{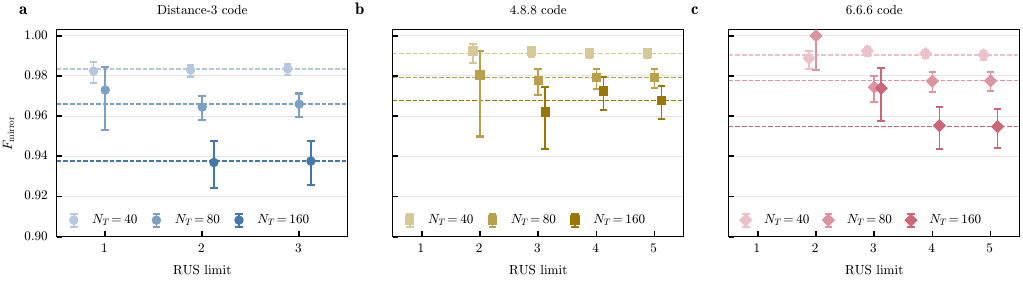}
\caption{\textbf{Mirror fidelity versus the RUS limit.}
$F_{\mathrm{mirror}}$ of the complete shots in which every preparation succeeded within the RUS limit, for 40, 80, and 160 $T$ gates.
These are the complete shots that a run with this limit would give.
The largest limit is the one used in the experiments, and dashed lines mark its fidelities.
Points at lower limits use subsets of the same shots and are therefore correlated.
Error bars are one-sigma Wilson intervals.}
\label{fig:si_rus_limit}
\end{figure}

A shot ends without a logical outcome if a preparation is rejected in every allowed attempt.
As for the memory experiments (Supplementary Section~\ref{sec:si_memory_decoding}), the complete shots in which every preparation succeeded within $L$ attempts are exactly the complete shots of a run with the lower limit $L$.
Their mirror fidelity does not change with $L$ beyond the statistical uncertainty, although lower limits remove the shots with the most rejected attempts (Supplementary Fig.~\ref{fig:si_rus_limit}).
The shots that needed the last allowed attempt contain 5, 7, and 8 failures in the distance-3, 4.8.8, and 6.6.6 codes, compared with 7.9, 4.8, and 6.5 expected from the other shots of the same length.

\begin{table}[htbp]
\centering
\small
\caption{\textbf{Hardware SU(2) mirror datasets.} Shot counts for each code and number of $T$ gates $N_T$, from which the infidelities in Supplementary Table~\ref{tab:datasets} are computed. 
Failures are shots whose final logical outcome does not match the input state. 
Numbers in parentheses give the contributions of $Z$- and $X$-basis inputs. 
The 6.6.6 data at $N_T=320$, 640, and 1000 allow up to six attempts per magic-state preparation.}
\label{tab:si_hardware_mirrors}
\setlength{\tabcolsep}{5pt}
\begin{tabular}{lrrrrr}
\toprule
Code & $N_T$ & Executed & Complete & Failures \\
\midrule
Distance-3 & 40 & 2,000 & 1,996 (996+1,000) & 33 (15+18) \\
 & 80 & 1,000 & 999 (519+480) & 34 (15+19)  \\
 & 160 & 500 & 497 (264+233) & 31 (16+15) \\
4.8.8 & 40 & 2,000 & 1,958 (955+1,003) & 17 (8+9)  \\
 & 80 & 1,000 & 963 (500+463) & 20 (12+8) \\
 & 160 & 500 & 466 (243+223) & 15 (9+6)  \\
6.6.6 & 40 & 2,000 & 1,983 (949+1,034) & 19 (8+11)  \\
 & 80 & 1,000 & 979 (509+470) & 22 (11+11)  \\
 & 160 & 500 & 464 (249+215) & 21 (12+9)  \\
 & 320 & 250 & 240 (137+103) & 23 (14+9) \\
 & 640 & 150 & 138 (66+72) & 34 (13+21)  \\
 & 1000 & 100 & 79 (35+44) & 24 (7+17) \\
\bottomrule
\end{tabular}
\end{table}

\begin{table}[htbp]
\centering
\small
\caption{\textbf{Summary of hardware memory and SU(2) mirror results.} Entries at each sequence length $N$ give failures / complete shots. Here $N$ is the number of teleportations in the memory experiments and the number of $T$ gates in the SU(2) mirror experiments. 
Failures are shots whose final logical outcome does not match the input state. 
Memory infidelities and suppression factors pool $N=40$ and 80, and mirror results fit $N=40$, 80, and 160 (Supplementary Table~\ref{tab:si_hardware_mirrors}). 
The memory infidelity $\epsilon$ is the infidelity per teleportation, with the memory shots decoded offline by global Frontier. 
The mirror infidelity $\epsilon_T$ is the entanglement infidelity per $T$ gate from the fit $F_{\mathrm{mirror}}=1/2+A(1-4\epsilon_T/3)^{N_T}$ of Methods. 
In the mirror experiments, the Bootstrap decoder chose the corrections during execution. 
The suppression factors $\Lambda_{3/5}^{\text{mem}}$ (memory) and $\Lambda_{3/5}^{T}$ ($T$ gate) divide the distance-3 infidelity by the distance-5 infidelity. }
\label{tab:datasets}
\footnotesize
\setlength{\tabcolsep}{2.5pt}
\begin{tabular}{@{}lcr@{\,/\,}lr@{\,/\,}lccr@{\,/\,}lr@{\,/\,}lr@{\,/\,}lr@{\,/\,}lr@{\,/\,}lr@{\,/\,}lcc@{}}
\toprule
 & & \multicolumn{6}{c}{Memory, per teleportation} & \multicolumn{14}{c}{SU(2) mirror, per $T$ gate} \\
\cmidrule(lr){3-8}\cmidrule(lr){9-22}
Code & $d$ & \multicolumn{2}{c}{$N=40$} & \multicolumn{2}{c}{$N=80$} & $\epsilon$ ($10^{-5}$) & $\Lambda_{3/5}^{\text{mem}}$ & \multicolumn{2}{c}{$N=40$} & \multicolumn{2}{c}{$N=80$} & \multicolumn{2}{c}{$N=160$} & \multicolumn{2}{c}{$N=320$} & \multicolumn{2}{c}{$N=640$} & \multicolumn{2}{c}{$N=1000$} & $\epsilon_T$ ($10^{-4}$) & $\Lambda_{3/5}^{T}$ \\
\midrule
Distance-3 & 3 & 14 & 2,000 & 27 & 1,994 & $17.1^{+2.9}_{-2.5}$ & -- & 33 & 1,996 & 34 & 999 & 31 & 497 & \multicolumn{2}{c}{--} & \multicolumn{2}{c}{--} & \multicolumn{2}{c}{--} & $6.39^{+0.68}_{-0.63}$ & -- \\
4.8.8 & 5 & 9 & 3,953 & 20 & 2,930 & $7.4^{+1.5}_{-1.2}$ & $2.32^{+0.63}_{-0.50}$ & 17 & 1,958 & 20 & 963 & 15 & 466 & \multicolumn{2}{c}{--} & \multicolumn{2}{c}{--} & \multicolumn{2}{c}{--} & $3.46^{+0.51}_{-0.46}$ & $1.84^{+0.35}_{-0.29}$ \\
6.6.6 & 5 & 13 & 3,591 & 17 & 2,653 & $8.4^{+1.7}_{-1.4}$ & $2.03^{+0.55}_{-0.43}$ & 19 & 1,983 & 22 & 979 & 21 & 464 & 23 & 240 & 34 & 138 & 24 & 79 & $4.11^{+0.55}_{-0.51}$ & $1.55^{+0.28}_{-0.23}$ \\
\bottomrule
\end{tabular}
\end{table}

The 4.8.8 code has a lower mirror failure probability than the distance-3 code at each of the three sequence lengths.
In total,  distance-3 shots contain 98 failures over 239,280 $T$ gates, and complete 4.8.8 shots contain 52 over 229,920.
The fit to the three lengths gives $\Lambda_{3/5}^{T}=1.84^{+0.35}_{-0.29}$.
The distance-5 reduction therefore persists over sequences of up to 160 gates, with a fresh magic state and a correction decoded during execution at every gate.

The reduction occurs for inputs in both bases, with $\Lambda_{3/5}^{T}=1.52^{+0.42}_{-0.32}$ for $Z$-basis inputs and $2.74^{+0.98}_{-0.68}$ for $X$-basis inputs.
The basis-resolved failure counts in Supplementary Table~\ref{tab:si_hardware_mirrors} are comparable in the two bases.
This is consistent with the exchange of $X$- and $Z$-type errors by the Hadamard in each teleportation.
In contrast, most of the distance-5 improvement in the memory experiments comes from $Z$-eigenstate inputs (Supplementary Section~\ref{sec:si_memory_decoding}).

The 6.6.6 experiments provide another distance-5 comparison at 40, 80, and 160 gates.
At these lengths, 62 failures in 3,426 complete shots give $\epsilon_T=4.11^{+0.55}_{-0.51}\times10^{-4}$ and $\Lambda_{3/5}^{T}=1.55^{+0.28}_{-0.23}$.
The sequences of 320, 640, and 1000 gates extend this to 143 failures in 3,883 complete shots, 78 with $X$-basis inputs and 65 with $Z$-basis inputs.
On their own, they give $\epsilon_T=4.99^{+1.20}_{-1.01}\times10^{-4}$ at 320 gates, $7.95^{+1.89}_{-1.53}\times10^{-4}$ at 640 gates, and $7.01^{+2.37}_{-1.70}\times10^{-4}$ at 1000 gates, with $A=1/2$.
These values lie 0.8, 2.4, and 1.6 standard deviations above the fit to 40, 80, and 160 gates.
A fit to all six lengths gives $\epsilon_T=5.04^{+0.46}_{-0.43}\times10^{-4}$ and $\Lambda_{3/5}^{T}=1.27^{+0.18}_{-0.16}$.

In all of these cases, the fitted amplitude reaches its upper bound $A=1/2$.
Thus within the statistical uncertainty, these lengths do not resolve a separate length-independent contribution from preparation and readout errors to logical infidelity of the $T$ gates.

\subsection{Decoder replay and timing}
\label{sec:si_decoder_replay}

We replay the recorded decoder calls of all complete mirror shots to compare the Bootstrap decoder with general decoders and to measure decoding times.

At each decision, every decoder receives the syndromes of the same window of three (distance-3 code) or four (distance-5 codes) teleportations that the Bootstrap decoder used on hardware.
There is one decision for every $T$ gate and one for the final readout.
Frontier~\cite{leverrier_frontier_2026}, Tesseract~\cite{beni_tesseract_2025}, BP-OSD~\cite{panteleev_degenerate_2021,roffe_decoding_2020}, and Relay-BP~\cite{muller_relay_2025} decode a detector error model of each window with fixed error rates.
Frontier uses the truncation parameter $K=512$, and Tesseract and Relay-BP use their default settings.
BP-OSD uses minimum-sum belief propagation with a scaling factor of 0.2 and at most 30 iterations, followed by ordered-statistics decoding of order 5 with the combination-sweep method; we chose these settings by comparing the logical failures of the memory shots for a range of settings.
Supplementary Table~\ref{tab:si_decoder_replay} lists how often each decoder agrees with every decision made on hardware.
The replayed Bootstrap decoder reproduces every decision.
However, when another decoder chooses a different correction at a $T$ gate, the replay does not determine the outcome of the shot, because the different correction changes the rest of the circuit.

Supplementary Table~\ref{tab:si_timing} lists the decoding and execution times quoted in the main text.
The Bootstrap decoder is timed with the same Guppy decoder with an Apple M3 Max processor. 
Each recorded decoder call is timed three times, and we use the median.
The timed interval contains only the decoding and excludes the communication between the decoder and the control system.
This replay also reproduces every decision made on hardware.
Most decodes find a set of at most $(d-1)/2$ faults that explains the syndromes.
The other decodes repeat the search with one more fault and, if this search also fails, use the single-block lookup table.
These decodes are the slowest.

Frontier is timed on the same laptop for the mirror shots where it decodes the same windows as the Bootstrap decoder.
For the memory shots, it decodes windows of three (distance-3 code) or four (distance-5 codes) teleportations, advanced by two teleportations at a time.
The streaming Frontier runs as a WebAssembly program on the Helios control system for the same setting.

\begin{table}[htbp]
\centering
\small
\caption{\textbf{Decoder replay of the SU(2) mirror experiments.} Each entry gives the number of shots in which the decoder agrees / disagrees with the hardware. A shot agrees if the decoder makes the same decision at every $T$ gate and at the final readout. Shots are pooled over all sequence lengths, $N_T=40$, 80, and 160 and, for the 6.6.6 code, also 320, 640, and 1000, and split by whether their final outcome is correct or wrong.}
\label{tab:si_decoder_replay}
\setlength{\tabcolsep}{5pt}
\begin{tabular}{lrrrrrr}
\toprule
 & \multicolumn{2}{c}{Distance-3} & \multicolumn{2}{c}{4.8.8} & \multicolumn{2}{c}{6.6.6} \\
\cmidrule(lr){2-3}\cmidrule(lr){4-5}\cmidrule(lr){6-7}
Decoder & Correct & Wrong & Correct & Wrong & Correct & Wrong \\
\midrule
Complete shots & 3,394 & 98 & 3,335 & 52 & 3,740 & 143 \\
\midrule
Bootstrap & 3,394 / 0 & 98 / 0 & 3,335 / 0 & 52 / 0 & 3,740 / 0 & 143 / 0 \\
Frontier & 3,394 / 0 & 98 / 0 & 3,293 / 42 & 39 / 13 & 3,653 / 87 & 103 / 40 \\
Tesseract & 3,389 / 5 & 97 / 1 & 3,297 / 38 & 37 / 15 & 3,659 / 81 & 96 / 47 \\
BP-OSD & 3,387 / 7 & 96 / 2 & 3,291 / 44 & 36 / 16 & 3,623 / 117 & 82 / 61 \\
Relay-BP & 2,776 / 618 & 46 / 52 & 2,924 / 411 & 25 / 27 & 3,202 / 538 & 41 / 102 \\
\bottomrule
\end{tabular}
\end{table}

\begin{table}[htbp]
\centering
\small
\caption{\textbf{Decoding and execution times.} Medians are over all complete shots of each code, which for $T$ gates are the 40-, 80-, and 160-gate shots and, for the 6.6.6 code, also the 320-, 640-, and 1000-gate shots. Medians of single Bootstrap decodes are over the decodes of all $T$ gates in these shots. Single-decode timings of the 640- and 1000-gate replays were not stored, so the slowest 6.6.6 decodes (marked $^{*}$) include the largest of the three timings of these decodes, an upper bound on the median of three used otherwise. Times per teleportation or per $T$ gate divide the time of a shot by its number of teleportations or $T$ gates.}
\label{tab:si_timing}
\begin{tabular}{lrrr}
\toprule
 & Distance-3 & 4.8.8 & 6.6.6 \\
\midrule
\multicolumn{4}{l}{\textit{Memory}} \\
Complete shots & 3,994 & 6,883 & 6,244 \\
Execution time per teleportation, median (ms) & 69 & 210 & 271 \\
Frontier decoding time per teleportation, median (ms) & 0.25 & 9.7 & 19 \\
Frontier decoding time per teleportation, slowest shot (ms) & 3.4 & 28 & 46 \\
Streaming Frontier decoding time per teleportation, median (ms) & 3.9 & 57 & 87 \\
Streaming Frontier decoding time per teleportation, slowest shot (ms) & 7.0 & 114 & 177 \\
\midrule
\multicolumn{4}{l}{\textit{Logical $T$ gates}} \\
Complete shots & 3,492 & 3,387 & 3,883 \\
Execution time per $T$ gate, median (ms) & 100 & 402 & 358 \\
Bootstrap decode, median (\textmu s) & 14 & 15 & 15 \\
Bootstrap decode, slowest (ms) & 0.050 & 5.8 & 7.1$^{*}$ \\
Decodes with a search for one more fault (\%) & 0.04 & 0.50 & 1.14 \\
Decodes that use the lookup table (\%) & 0.04 & 0.12 & 0.20 \\
Slowest decode without the additional search (ms) & 0.033 & 0.11 & 0.32$^{*}$ \\
Bootstrap decoding time per $T$ gate, median (\textmu s) & 14.4 & 17.2 & 18.0 \\
Frontier decoding time per $T$ gate, median (ms) & 0.22 & 25 & 33 \\
\bottomrule
\end{tabular}
\end{table}

\section{Frontier uncertainty and postselection}
\label{sec:si_postselection}
A syndrome record does not determine the correction with certainty, because different fault sets can produce the same syndromes but act differently on the logical qubit.
Given a circuit-level noise model and a syndrome record, Frontier~\cite{leverrier_frontier_2026} approximates the posterior probability of each logical class by summing, for each class, the probabilities of the most likely fault sets compatible with the record.
In a $T$-gate sequence, a class fixes the correction at every gate and the final readout.
The Frontier uncertainty of a shot is the posterior probability that the class chosen by the decoder is wrong.

\begin{figure}[htbp]
\centering
\includegraphics[scale=1]{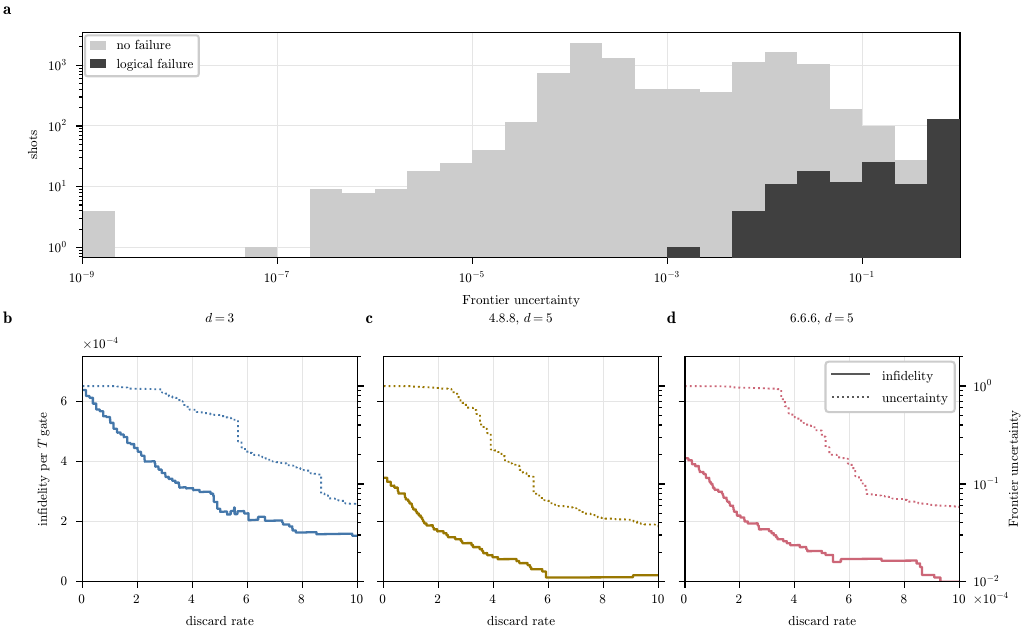}
\caption{\textbf{Frontier uncertainty and postselection of the $T$-gate mirror experiments.}
\textbf{a}, Distribution of the Frontier uncertainty over all complete 40-, 80-, and 160-gate shots, for shots without (light gray) and with (dark gray) a logical failure.
Uncertainties below $10^{-9}$ are counted in the leftmost bin.
\textbf{b}--\textbf{d}, Infidelity per $T$ gate of the retained shots and the Frontier uncertainty, versus the discard rate per $T$ gate, for the distance-3 (\textbf{b}), 4.8.8 (\textbf{c}), and 6.6.6 (\textbf{d}) codes.
Solid lines show the infidelity (left axis), and dotted lines show the Frontier uncertainty (right axis).}
\label{fig:si_frontier_uncertainty}
\end{figure}

For the mirror experiments, Frontier evaluates the corrections that the Bootstrap decoder applied during execution, using the complete syndrome record of each shot.
The uncertainty depends only on the syndromes, never on the final outcome.
We compute it for every complete shot at 40, 80, and 160 gates; the 320-, 640-, and 1000-gate 6.6.6 sequences are not included.
For each shot, we generate a DEM with the circuit-level noise model of the memory experiments (Supplementary Section~\ref{sec:si_memory_decoding}), propagating every fault through the executed circuit with \texttt{Stim}~\cite{gidney_stim_2021}.
The DEM describes the circuit that the shot executed, which depends on its input state, its random sequence of $T$ and $T^\dagger$ gates, and the corrections chosen on hardware.
In the stabilizer simulation that generates the DEM, every $T$ and $T^\dagger$ gate in the magic-state preparations is replaced by $S$ and $S^\dagger$.
Frontier uses the truncation parameter $K=512$ and the parameter $\Delta=10^{9}$ of Ref.~\cite{leverrier_frontier_2026}.
Failures are concentrated at large uncertainty (Supplementary Fig.~\ref{fig:si_frontier_uncertainty}a).
None of the 5,025 shots with an uncertainty below $10^{-3}$ failed, while 128 of the 247 shots with an uncertainty of $1/2$ or more did.

\begin{figure}[htbp]
\centering
\includegraphics[scale=1]{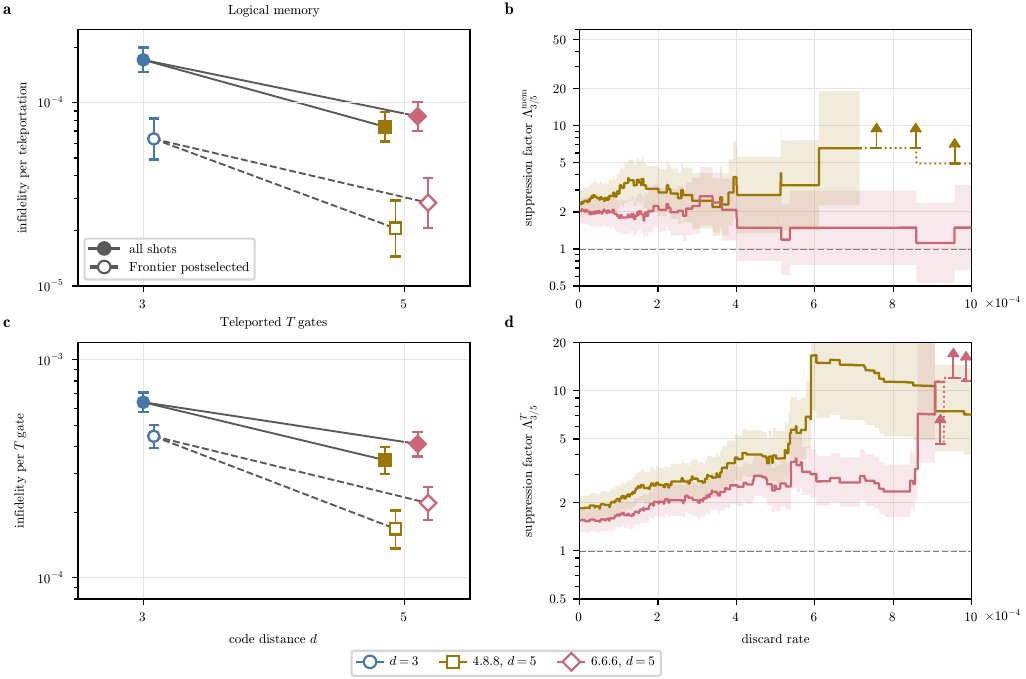}
\caption{\textbf{Distance suppression with Frontier postselection.}
\textbf{a}, Memory infidelity per teleportation versus code distance, pooling 40 and 80 teleportations.
At a discard rate of $2\times10^{-4}$, the suppression factor from the distance-3 to the 4.8.8 code is $\Lambda_{3/5}^{\text{mem}}=3.07^{+1.67}_{-1.08}$ and the factor from the distance-3 to the 6.6.6 code is $2.23^{+1.11}_{-0.74}$.
\textbf{b}, Memory suppression factors versus discard rate.
Where no 4.8.8 failures remain, arrows show the lower endpoints of intervals that are unbounded above.
\textbf{c}, Infidelity per $T$ gate versus code distance, fitted to 40, 80, and 160 gates.
The suppression factor from the distance-3 to the 4.8.8 code is $\Lambda_{3/5}^{T}=1.84^{+0.35}_{-0.29}$ for all complete shots and $2.66^{+0.72}_{-0.55}$ with postselection.
The factor from the distance-3 to the 6.6.6 code is $1.55^{+0.28}_{-0.23}$ and $2.02^{+0.49}_{-0.39}$, respectively.
\textbf{d}, $T$-gate suppression factors versus discard rate.
In \textbf{a} and \textbf{c}, filled markers and solid lines use all  shots, and open markers and dashed lines use Frontier postselection at a discard rate per teleportation of $2\times10^{-4}$.
Markers are offset horizontally for clarity.
Error bars are one-sigma Wilson intervals in \textbf{a} and \textbf{c}.}
\label{fig:si_frontier_suppression}
\end{figure}

Postselection discards the shots with the largest Frontier uncertainty from each experiment.
The number of discarded shots is the discard rate times $N_T$ times the number of complete shots, rounded down.
In Fig.~\ref{fig:si_frontier_uncertainty}b--d) 
we  compare the Frontier uncertainity for 40-, 80-, and 160-gate shots for the distance-3, 4.8.8 and 6.6.6 code.
For a  discard rate of $2\times10^{-4}$, 22 of 33, 24 of 34, and 22 of 31 failures remain in the distance-3 code at 40, 80, and 160 gates.
In the 4.8.8 code, 8 of 17, 9 of 20, and 8 of 15 remain, and in the 6.6.6 code, 7 of 19, 14 of 22, and 12 of 21 remain (Supplementary Table~\ref{tab:tseq_selected_cutoff}).
Pooled over the three sequence lengths, the retained shots give $\Lambda_{3/5}^{T}=2.66^{+0.72}_{-0.55}$ for the 4.8.8 code and $2.02^{+0.49}_{-0.39}$ for the 6.6.6 code, compared with 1.84 and 1.55 for the same three lengths without postselection (Supplementary Fig.~\ref{fig:si_frontier_suppression}c,d).

\begin{table}[htbp]
\centering
\small
\caption{\textbf{Hardware SU(2) mirror results with Frontier postselection.} Complete shots, logical failures, and infidelity per $T$ gate, $\epsilon_T$, obtained at each length from $F_{\mathrm{mirror}}=1/2+(1/2)(1-4\epsilon_T/3)^{N_T}$ (Supplementary Section~\ref{sec:si_t_sequence}), for each code at $N_T=40$, 80, and 160, with every complete shot retained and after postselection at a discard rate of $2\times10^{-4}$.}
\label{tab:tseq_selected_cutoff}
\setlength{\tabcolsep}{6pt}
\begin{tabular}{lrrrrrrr}
\toprule
& & \multicolumn{3}{c}{All complete shots} & \multicolumn{3}{c}{Postselected} \\
\cmidrule(lr){3-5}\cmidrule(lr){6-8}
Code & $N_T$ & Shots & Failures & $\epsilon_T$ ($10^{-4}$) & Shots & Failures & $\epsilon_T$ ($10^{-4}$) \\
\midrule
Distance-3 & 40 & 1,996 & 33 & 6.30 & 1,981 & 22 & 4.21 \\
 & 80 & 999 & 34 & 6.61 & 984 & 24 & 4.69 \\
 & 160 & 497 & 31 & 6.24 & 482 & 22 & 4.49 \\
4.8.8 & 40 & 1,958 & 17 & 3.28 & 1,943 & 8 & 1.55 \\
 & 80 & 963 & 20 & 3.98 & 948 & 9 & 1.80 \\
 & 160 & 466 & 15 & 3.12 & 452 & 8 & 1.69 \\
6.6.6 & 40 & 1,983 & 19 & 3.63 & 1,968 & 7 & 1.34 \\
 & 80 & 979 & 22 & 4.31 & 964 & 14 & 2.76 \\
 & 160 & 464 & 21 & 4.45 & 450 & 12 & 2.57 \\
\bottomrule
\end{tabular}
\end{table}

For the memory experiments, we compute the Frontier uncertainty in the similar way for all 17,121 complete shots in Supplementary Fig.~\ref{fig:si_memory_frontier_uncertainty}.
In this case the uncertainty is studied for the  with the detector error models of Supplementary Section~\ref{sec:si_memory_decoding}.
None of the 1,197 shots with a trivial syndrome failed, and one of the 13,072 other shots with an uncertainty below $10^{-3}$ did.
At discard rate of $2\times10^{-4}$ per teleportation  the pooled infidelity per teleportation falls from $17.1\times10^{-5}$ to $6.3\times10^{-5}$ for the distance-3 code, from $7.4\times10^{-5}$ to $2.1\times10^{-5}$ for the 4.8.8 code, and from $8.4\times10^{-5}$ to $2.8\times10^{-5}$ for the 6.6.6 code.
The suppression factors become $\Lambda_{3/5}^{\text{mem}}=3.1^{+1.7}_{-1.1}$ for the 4.8.8 code and $2.2^{+1.1}_{-0.7}$ for the 6.6.6 code, compared with 2.32 and 2.03 with every complete shot retained (Supplementary Fig.~\ref{fig:si_frontier_suppression}a,b).

\begin{figure}[htbp]
\centering
\includegraphics[scale=1]{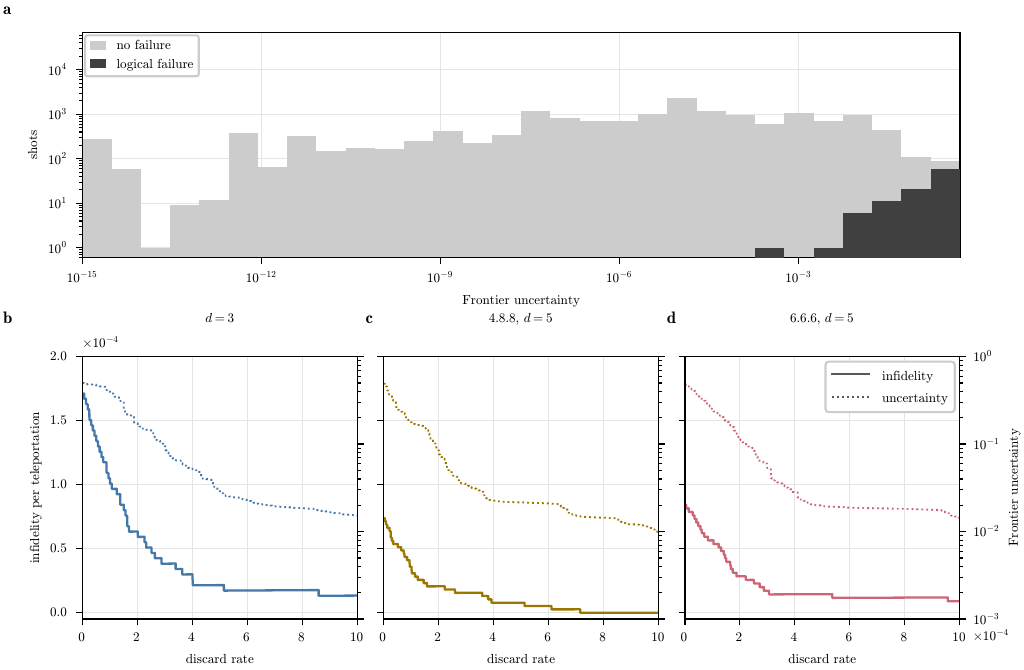}
\caption{\textbf{Frontier uncertainty and postselection of memory experiment.}
\textbf{a}, Distribution of the Frontier uncertainty over the complete shots of all six memory experiments, for shots without (light gray) and with (dark gray) a logical failure.
Shots with a trivial syndrome are not decoded and are not shown, and uncertainties below $10^{-15}$, including zero when Frontier finds a single logical class, are counted in the leftmost bin.
\textbf{b}--\textbf{d}, Infidelity per teleportation of the retained shots and the  Frontier uncertainty, versus the discard rate per teleportation, for the distance-3 (\textbf{b}), 4.8.8 (\textbf{c}), and 6.6.6 (\textbf{d}) codes.
Solid lines show the infidelity (left axis), and dotted lines show the Frontier uncertainty (right axis).
The 40- and 80-teleportation experiments of each code are pooled.}
\label{fig:si_memory_frontier_uncertainty}
\end{figure}

\section{Compiled rotations from the measured \texorpdfstring{$T$}{T}-gate infidelity}
\label{sec:si_rotation_synthesis}

The infidelity per $T$ gate sets the accuracy of compiled single-qubit rotations.
A synthesis algorithm approximates a target rotation $U$ by a Clifford+$T$ sequence $V$.
The number $N_T$ of $T$ gates in $V$ grows as $\log_2\delta^{-1}$ as the synthesis error $\delta$ decreases.
A closer approximation therefore lowers the synthesis error at the cost of more accumulated gate infidelity.
Here we apply the analysis of Ref.~\cite{omanakuttan_threshold_2025} to the measured infidelities per $T$ gate, $\epsilon_T=6.39\times10^{-4}$ in the distance-3 code, $3.46\times10^{-4}$ in the 4.8.8 code, and $4.11\times10^{-4}$ in the 6.6.6 code.
These values come from fits to the 40-, 80-, and 160-gate mirror sequences (Supplementary Section~\ref{sec:si_t_sequence}).
Every gridsynth~\cite{ross_selinger_2016} sequence places a Hadamard between consecutive $T$ gates.
This gives the same alternation of $T_Z=T$ and $T_X=HTH$ gates as in the SU(2) mirror sequences.
Apart from additional transversal $S$ gates, compiled rotations therefore use the $T$ gate in the same form as the mirror experiments in which $\epsilon_T$ was measured.

We define $\delta$ by $1-\delta^2=\lvert\mathrm{Tr}(U^\dagger V)\rvert^2/4$.
To leading order, $\delta$ equals the operator-norm distance, minimized over the global phase, that synthesis algorithms use~\cite{omanakuttan_threshold_2025}.
Under the logical depolarizing model of Methods, the $N_T$ gate errors contract the Bloch vector by $p^{N_T}$ with $p=1-\tfrac43\epsilon_T$.
The rotation therefore has entanglement infidelity
\begin{equation}
\mathcal I_{\mathrm{rot}}=\tfrac34\bigl(1-p^{N_T}\bigr)+p^{N_T}\delta^2\approx N_T\epsilon_T+\delta^2.
\label{eq:si_irot}
\end{equation}
This estimate applies to both gridsynth and trasyn~\cite{hao_trasyn_2025} outputs.
Additional Clifford operations outside the measured teleportation gadget, including transversal $S$ gates and the Clifford gates at either end of the sequence, are treated as ideal.

\begin{figure}[htbp]
\centering
\includegraphics[scale=1]{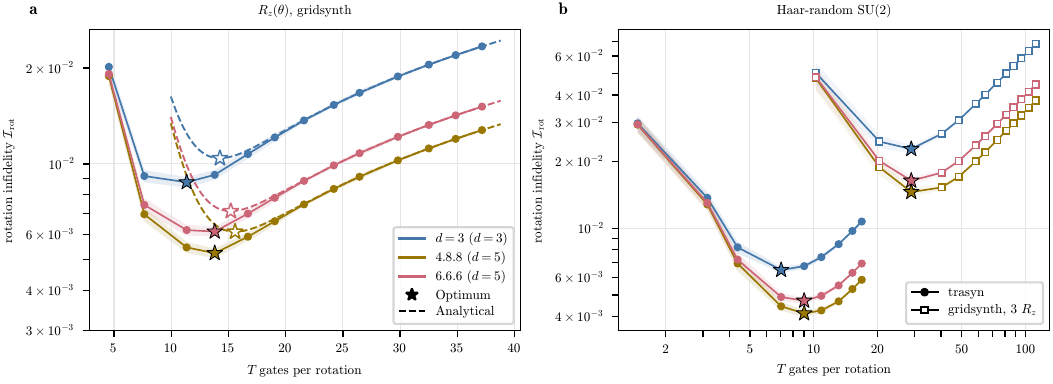}
\caption{\textbf{Compiled rotations from the measured $T$-gate infidelity.}
\textbf{a}, Entanglement infidelity $\mathcal I_{\mathrm{rot}}$ of $R_z(\theta)$ synthesized by gridsynth versus the mean number of $T$ gates per rotation, using the measured $\epsilon_T$ of each code and Eq.~\eqref{eq:si_irot}.
Solid lines give the mean over 40 random angles and bands give its standard error.
Filled stars mark the lowest sampled means.
Dashed lines are analytical curves that use the leading-order scaling $N_T=3\log_2\delta^{-1}$ of Ref.~\cite{ross_selinger_2016}, 
shown for $\delta\leq0.1$ and 
open stars mark their minima.
\textbf{b}, As in \textbf{a}, for 40 Haar-random SU(2) rotations synthesized directly by trasyn at each $T$-gate budget (filled circles) or as three gridsynth $R_z$ rotations (open squares).}
\label{fig:si_rotation_synthesis}
\end{figure}

With the measured $\epsilon_T$, the lowest sampled mean infidelity for Haar-random SU(2) rotations synthesized by trasyn is $6.5\times10^{-3}$ with 7 $T$ gates in the distance-3 code.
In the 4.8.8 and 6.6.6 codes, it is $4.1\times10^{-3}$ and $4.7\times10^{-3}$ with 9 $T$ gates (Supplementary Fig.~\ref{fig:si_rotation_synthesis}b).
Relative to the distance-3 code, this is a reduction by factors of 1.6 and 1.4.
These factors are smaller than $\Lambda_{3/5}^{T}=1.84$ and 1.55, because the optimal sequence lengthens as $\epsilon_T$ falls.
For $R_z(\theta)$, the lowest sampled mean infidelities in the distance-3, 4.8.8, and 6.6.6 codes are $8.8\times10^{-3}$, $5.2\times10^{-3}$, and $6.1\times10^{-3}$ with gridsynth (Supplementary Fig.~\ref{fig:si_rotation_synthesis}a).
With trasyn, they are $7.2\times10^{-3}$, $4.9\times10^{-3}$, and $5.4\times10^{-3}$.
Compiling an SU(2) rotation as three $R_z$ rotations gives $2.3\times10^{-2}$, $1.5\times10^{-2}$, and $1.6\times10^{-2}$.
These values are about 3.5 times higher than with direct synthesis by trasyn.

Supplementary Table~\ref{tab:si_rotation_synthesis} lists the optima of the fitted relations, which lie slightly below these sampled minima.
For $G$ rotations whose errors add incoherently, the circuit infidelity is $1-(1-\mathcal I_{\mathrm{rot}})^G$.
With the fitted optima, a 10\% circuit-infidelity budget allows about 13 $R_z$ or 17 SU(2) rotations in the distance-3 code, 22 or 28 in the 4.8.8 code, and 19 or 24 in the 6.6.6 code.

\begin{table}[htbp]
\centering
\small
\caption{\textbf{Fitted optima for rotation synthesis with the measured and extrapolated $T$-gate infidelities.}
For each method, the table lists the $N_T$ and $\delta_{\mathrm{opt}}$ that minimize $\mathcal I_{\mathrm{rot}}$ in Eq.~\eqref{eq:si_irot} for the fitted $N_T(\delta)$.
$G_{\max}$ is the number of rotations at which the combined infidelity $1-(1-\mathcal I_{\mathrm{rot}})^G$ of incoherently accumulating errors reaches 0.1, for $R_z$ by gridsynth and SU(2) by trasyn.
The measured $\epsilon_T$ carry one-sigma profile-likelihood intervals.
The other columns use the central values.
} 
\label{tab:si_rotation_synthesis}
\setlength{\tabcolsep}{5pt}
\begin{tabular}{lr@{\hskip 12pt}rrr@{\hskip 12pt}rrr@{\hskip 12pt}rr@{\hskip 12pt}rr}
\toprule
 & & \multicolumn{8}{c}{Fitted optima} & \multicolumn{2}{c}{Circuit budget} \\
\cmidrule(lr){3-10}\cmidrule(lr){11-12}
 & & \multicolumn{3}{c}{$R_z$, gridsynth} & \multicolumn{3}{c}{SU(2), trasyn} & \multicolumn{2}{c}{SU(2), 3 $R_z$} & \multicolumn{2}{c}{$G_{\max}$} \\
\cmidrule(lr){3-5}\cmidrule(lr){6-8}\cmidrule(lr){9-10}\cmidrule(lr){11-12}
Code & $\epsilon_T$ ($10^{-4}$) & $N_T$ & $\delta_{\mathrm{opt}}$ & $\mathcal I_{\mathrm{rot}}$ ($10^{-3}$) & $N_T$ & $\delta_{\mathrm{opt}}$ & $\mathcal I_{\mathrm{rot}}$ ($10^{-3}$) & $N_T$ & $\mathcal I_{\mathrm{rot}}$ ($10^{-3}$) & $R_z$ & SU(2) \\
\midrule
$d=3$ & $6.39^{+0.68}_{-0.63}$ & 10.3 & 0.038 & 8.01 & 7.4 & 0.037 & 6.06 & 27.4 & 21.79 & 13 & 17 \\
4.8.8, $d=5$ & $3.46^{+0.51}_{-0.46}$ & 11.7 & 0.028 & 4.84 & 8.7 & 0.027 & 3.75 & 31.8 & 13.40 & 22 & 28 \\
6.6.6, $d=5$ & $4.11^{+0.55}_{-0.51}$ & 11.3 & 0.031 & 5.58 & 8.3 & 0.030 & 4.29 & 30.6 & 15.38 & 19 & 24 \\
\bottomrule
\end{tabular}
\end{table}

\section{Spacetime resources}
\label{sec:si_resources}

For every hardware dataset, Supplementary Table~\ref{tab:si_resources} lists the number of qubits in use, the two-qubit gates and duration of a  shot, their spacetime volume, and the measured fidelity.

Each teleportation consists of a resource-state preparation and a transversal coupling of the two blocks.
The coupling takes 7, 17, and 19 two-qubit gates in the distance-3, 4.8.8, and 6.6.6 codes.
One attempt to prepare $\ket{0}_L$ or $\ket{+}_L$ takes 11, 53, and 76 two-qubit gates, and one attempt to prepare $\ket{T}_L$ takes 28, 140, and 143.
A rejected attempt runs the full circuit, so the number of attempts multiplies this cost (Supplementary Fig.~\ref{fig:si_preparation_attempts}).
On average, an accepted magic state takes 1.03, 1.24, and 1.23 attempts.
An accepted stabilizer state in the memory experiments takes 1.01, 1.07, and 1.12.
A teleported $T$ gate therefore uses 36, 191, and 195 two-qubit gates.
The magic-state preparation accounts for 80\%, 91\%, and 90\% of these gates.
The preparation also sets the peak number of qubits.
This peak comprises the data block, the block being prepared, and the ancillas in use at once.
The preparation of $\ket{T}_L$ uses at most 5, 16, and 18 ancillas at once, and that of $\ket{0}_L$ uses at most 1, 9, and 13.

Per $T$ gate, a distance-5 code uses 5.3 to 5.5 times as many two-qubit gates as the distance-3 code and 10.4 to 10.5 times the spacetime volume.
In return, its infidelity is lower by $\Lambda_{3/5}^{T}=1.84$ in the 4.8.8 code and 1.55 in the 6.6.6 code.
Per teleportation in the memory experiments, the spacetime volume grows by factors of 8.7 and 13.3, and the infidelity falls by $\Lambda_{3/5}^{\text{mem}}=2.32$ and 2.03.
At distance 5, the cost of a $T$ gate is therefore set mainly by the gate count and acceptance rate of the magic-state preparation.

\begin{table}[htbp]
\centering
\small
\caption{\textbf{Spacetime resources of the hardware experiments.}
Peak number of qubits in use, two-qubit gates, duration, spacetime volume, and fidelity of a shot for each code and sequence length $N$.
The sequence length is the number of teleportations in the memory experiments and the number of $T$ gates in the SU(2) mirror experiments.
The peak qubit number is the largest number of qubits in use at once: the data block, the block being prepared, and the ancillas of its preparation.
Two-qubit gate counts are means over complete shots and include repeated preparation attempts.
Durations are medians over complete shots.
The spacetime volume is and upper bound of the product of the peak qubit number and the duration.
The fidelity is the fraction of complete shots whose final logical outcome matches the input state.}
\label{tab:si_resources}
\setlength{\tabcolsep}{4pt}
\begin{tabular}{llrrrrrr}
\toprule
Experiment & Code & $N$ & Peak qubits & Two-qubit gates & Duration (s) & Spacetime volume (qubit\,s) & Fidelity (\%) \\
\midrule
Memory & Distance-3 & 40 & 15 & 735 & 2.7 & 41 & 99.30 \\
 & & 80 & 15 & 1,458 & 5.6 & 84 & 98.65 \\
 & 4.8.8 & 40 & 43 & 3,009 & 8.4 & 361 & 99.77 \\
 & & 80 & 43 & 5,963 & 16.8 & 722 & 99.32 \\
 & 6.6.6 & 40 & 51 & 4,236 & 10.9 & 554 & 99.64 \\
 & & 80 & 51 & 8,392 & 21.7 & 1,105 & 99.36 \\
\midrule
SU(2) mirror & Distance-3 & 40 & 19 & 1,480 & 4.0 & 76 & 98.35 \\
 & & 80 & 19 & 2,914 & 8.0 & 151 & 96.60 \\
 & & 160 & 19 & 5,789 & 16.0 & 303 & 93.76 \\
 & 4.8.8 & 40 & 50 & 7,943 & 16.3 & 815 & 99.13 \\
 & & 80 & 50 & 15,551 & 31.9 & 1,597 & 97.92 \\
 & & 160 & 50 & 30,544 & 62.7 & 3,134 & 96.78 \\
 & 6.6.6 & 40 & 56 & 8,112 & 14.5 & 813 & 99.04 \\
 & & 80 & 56 & 16,031 & 28.5 & 1,598 & 97.75 \\
 & & 160 & 56 & 31,942 & 56.8 & 3,184 & 95.47 \\
 & & 320 & 56 & 62,969 & 111.9 & 6,268 & 90.42 \\
 & & 640 & 56 & 125,747 & 224.2 & 12,557 & 75.36 \\
 & & 1000 & 56 & 198,142 & 353.8 & 19,812 & 69.62 \\
\bottomrule
\end{tabular}
\end{table}

\putbib[bib]
\end{bibunit}

\section*{Disclaimer}
This paper was prepared for informational purposes with contributions from the Global Technology Applied Research center of JPMorgan Chase \& Co. This paper is not a product of the Research Department of JPMorgan Chase \& Co. or its affiliates. 
Neither JPMorgan Chase \& Co. nor any of its affiliates makes any explicit or implied representation or warranty and none of them accept any liability in connection with this paper, including, without limitation, with respect to the completeness, accuracy, or reliability of the information contained herein and the potential legal, compliance, tax, or accounting effects thereof. 
This document is not intended as investment research or investment advice, or as a recommendation, offer, or solicitation for the purchase or sale of any security, financial instrument, financial product or service, or to be used in any way for evaluating the merits of participating in any transaction.

\end{document}